\documentclass[11pt]{article}
\usepackage[margin=1in]{geometry}
\usepackage{amsmath,amssymb,bm}
\usepackage[colorlinks,linkcolor=blue,citecolor=blue]{hyperref}
\usepackage{xcolor}
\usepackage{graphicx}
\newcommand{\cs}{c_s}
\newcommand{\Hthree}{\mathbb{H}^3}

\newcommand{\hh}{[h_X\!\cdot\!h_Y]}

\numberwithin{equation}{section}
\title{Asymptotic detectors in an expanding quantum fluid}
\author{Walter D. Goldberger$^{1,}$\thanks{\texttt{walter.goldberger@yale.edu}}
\ and Petar Tadi\'c$^{2,3,}$\thanks{\texttt{petar.tadic@physics.ox.ac.uk}}\\[6pt]
{\small\it $^{1}$Department of Physics, Yale University, 217 Prospect St., New Haven, CT 06520, USA}\\
{\small\it $^{2}$Department of Physics, University of Oxford, Oxford, OX1 3PU, United Kingdom}\\
{\small\it $^{3}$ Institute for Interdisciplinary and Multidisciplinary Studies, University of Montenegro,}\\
{\small\it 81000 Podgorica, Montenegro}}
\date{\today}
\begin{document}
\maketitle
\begin{abstract}
\noindent We consider the nature of asymptotic observables in the context of relativistic quantum hydrodynamics in time dependent backgrounds.   For our purposes, we take quantum hydrodynamics to encompass the zero temperature limits of theories which at low energies behave either as superfluids (a single longitudinal phonon) or as perfect fluids, with both phonon and transverse (vortex) Goldstone modes.  In both cases, we consider fluids with equation of state $p=c_s^2\rho$, and constant speed of sound $c_s$.  We define the quantum theory in initial states corresponding to minimal uncertainty (Gaussian) wavefunctionals, centered around a classical $O(3,1)$ invariant (Milne) solution of the hydrodynamic equations, whose comoving coordinates describe Minkowski spacetime in linearly expanding hyperbolic spacelike surfaces.   The natural detectors are static and timelike relative to the Minkowski frame in which the flow expands radially, and live near the conformal boundary $S^2=\partial\Hthree$ of hyperbolic space.   For $c_s^2\neq 1/3$, properly defining the asymptotic observers requires a dynamical quench from the hydrodynamic phase to a late $p=0$ phase of free-streaming particles that reach the detector.   In this scenario, we obtain model-independent results for energy and angular momentum correlators by constructing a three-dimensional defect effective field theory of the quench dynamics.   For conformal quantum fluids ($c_s^2=1/3$) quantization in the Milne background is equivalent to dynamics on $\mathbb{R}\times\Hthree$, and detector correlators are well defined without a transition to free-streaming behavior.   Furthermore, in the absence of vortex modes, analytic continuation from $\Hthree$ to $S^3$ reproduces recent results on the conformal collider physics of superfluids.   For both conformal and non-conformal fluids, the asymptotic correlators at large rapidity take the form of those of a two-dimensional field theory living on the celestial sphere $\partial\Hthree$.
\end{abstract}

\newpage

{\hypersetup{linkcolor=black}\tableofcontents}

\section{Introduction}

The quantities that can be measured far from a system that radiates or expands are, most naturally, the fluxes of its conserved charges through a distant surface.   The idea that energy is localized in space, and moves with a definite direction and rate, goes back to Umov, who formulated it for fluids and elastic media~\cite{umow1874ableitung}, and to Poynting, who identified the corresponding flux for the electromagnetic field~\cite{poynting1884transfer}.   In general relativity, where the energy of the gravitational field has no local definition, the flux of energy through null infinity introduced by Bondi, van der Burg and Metzner and by Sachs~\cite{Bondi:1962px,Sachs:1962wk} is among the few quantities that have an invariant meaning independent of coordinates.   In a collider experiment the energy flux, integrated over time on a sphere at infinity, is what a calorimeter measures.   Its correlation functions were introduced in the study of $e^+e^-$ annihilation in QCD~\cite{PhysRevLett.41.1585,PhysRevD.19.2018}, later expressed in terms of the energy-momentum tensor~\cite{Sveshnikov:1995vi,Korchemsky:1999kt}, and studied in conformal field theories~\cite{Hofman:2008ar}, see ref.~\cite{Moult:2025nhu} for a review of applications to phenomenology and formal quantum field theory.   In each of these examples the observable is defined by a conserved current alone, without reference to the particle content of the theory.

However, these constructions assume that the system is initially spatially localized, and at late times settles down to the vacuum, with its charges carried off to null infinity by radiation.   It is therefore natural to ask what the asymptotic observables are for a medium that fills space and does not stop evolving in time.   Cosmology is a well studied, extreme, example:   an expanding universe need not have an asymptotic region in which detectors can be placed, and the quantities one computes are instead correlation functions at a fixed time, in a given initial state~\cite{Weinberg:2005vy,Maldacena:2002vr}.   Fluids that expand into empty space are an intermediate case.   One example of this is believed to be produced in heavy ion collisions, where energy correlators can be introduced to probe its hydrodynamic expansion~\cite{Barata:2026pgh}.   Another arises in conformal field theory, where an operator of large global charge $Q$ creates a state that, after a map to the cylinder, is a superfluid~\cite{Hellerman:2015nra,Monin:2016jmo}.   The energy correlators in this state factorize at leading order in the large charge expansion~\cite{Firat:2023lbp}, and their first connected correction is determined by the phonons of the superfluid~\cite{Cuomo:2025pjp}.

In this paper we address the question in a simple setting where it has a definite answer.   We study fluctuations of relativistic quantum hydrodynamics about a classical solution in which the fluid expands radially and fills the forward lightcone of a point in Minkowski spacetime.   In comoving coordinates the flow is described by the Milne spacetime, an open Friedmann-Robertson-Walker universe whose scale factor grows linearly with proper time.   We quantize the hydrodynamic fluctuations as one would quantize fields in a cosmological background, starting from a state that is specified on an initial time slice, and not by a local operator acting on the vacuum.   The underlying spacetime is nevertheless flat, so that there are inertial observers at arbitrarily large distances from the center of the expansion, who record the fluxes of energy and angular momentum as the fluid reaches them.   The model therefore has both the time dependence of a cosmological background as well as an asymptotic region in which observables can be defined.

By `quantum hydrodynamics' we mean the quantization, at zero temperature, of the low energy excitations of a superfluid (the phonons), or of a perfect fluid, defined by the effective Lagrangian introduced in~\cite{Dubovsky:2005xd,Dubovsky:2011sj,Soper2008CFT}.  In the latter case, the long wavelength degrees of freedom are the Goldstone modes of the symmetries that are spontaneously broken by the flow.   They consist of a longitudinal phonon, as in the superfluid, as well as transverse (vortex) modes.

It is these vortex modes that are the source of the difficulties in interpreting the quantum theory, since the volume preserving symmetries of the theory imply the absence of restoring forces and a dispersion relation $\omega_T({\vec k})=0$ for a background that is static.   By conservation of vorticity, each mode ${\vec k}$ then behaves as an independent quantum free particle, and lacks a normalizable ground state.   The question of how to interpret this theory goes back to Landau~\cite{Landau:1941lul}, and was revisited from the point of view of effective field theory in ref.~\cite{Endlich:2010hf}.   More recently, refs.~\cite{Dersy:2022kjd,Cuomo:2024ekf} described the physics near the non-perturbative vacuum, where the excitations are quasiparticles (vortons) with a quadratic dispersion relation.

In ref.~\cite{Goldberger:2025mgb} we took a complementary approach, where we started with the classical Lagrangian of the perfect fluid and quantized it on Gaussian states that are far from the vacuum and centered on a classical flow.   The width of such a state acts as an infrared regulator for the vortex modes, such that correlation functions can be computed in perturbation theory.   That analysis was restricted to the quantum fluctuations of a fluid at rest, where the natural observables are the correlation and response functions of the conserved currents of the hydrodynamic fields.   On the other hand, an expanding fluid differs:   the background is not invariant under time translations, there is no static state to which a response can be referred, and the fluid carries energy to infinity already at the classical level.   The natural observables are then not response functions, but the correlations between the fluxes recorded by distant detectors immersed in the fluid.

Here we extend the approach of ref.~\cite{Goldberger:2025mgb} to the Milne flow, in which the fluid moves with velocity ${\vec v}={\vec x}/t$ relative to Minkowski coordinates.   It is the three-dimensional version of Bjorken flow~\cite{Bjorken:1982qr}, invariant under the Lorentz group $O(3,1)$, which acts on the surfaces of constant comoving proper time $\tau$ as the isometries of hyperbolic space $\Hthree$.   We take the equation of state to be $p=c_s^2\rho$ with constant $c_s$, and the initial state to be an $O(3,1)$ invariant Gaussian wavefunctional.   Such a state is specified by two functions $\kappa_L(\nu)$ and $\kappa_T(\nu)$ of the spectral parameter $\nu$ on $\Hthree$, one for the phonons and one for the vortex modes.

Our detectors are at rest in the Minkowski frame, at a fixed distance $R\rightarrow\infty$ from the center of the expansion.   Because the fluid elements move on timelike trajectories, and reach timelike rather than null infinity, these are not the detectors of collider physics.   Their worldlines are timelike, and once they enter the lightcone they sit at the conformal boundary $S^2=\partial\Hthree$ of the surfaces of constant $\tau$.   A detector is labeled by its direction ${\vec n}$ and by the rapidity $\zeta$ of the fluid element that it sees.   We study the two-point functions of the energy flux ${\cal E}({\vec n},\zeta)$ and of the angular momentum flux ${\vec{\cal J}}({\vec n},\zeta)$.

For $c_s^2\neq 1/3$ the fluctuations of the flux, relative to its background value, either decay or grow as $R\rightarrow\infty$.  Therefore, in order to formulate well defined observables, we need to assume that the fluid undergoes a quench, i.e. a transition to a late zero pressure phase whose particles stream freely to the detectors.   This is similar in spirit to the freeze-out prescription of ref.~\cite{Cooper:1974mv} in heavy ion physics.   When the transition is fast relative to the $p=c_s^2\rho$ hydrodynamic phase, it can be described model-independently by an effective field theory (EFT) localized on a spacelike defect, which we discuss in sec.~\ref{sec:detectors}.   To leading order in the EFT description, we calculate the two-point correlations between detectors that measure energy and angular momentum flux during the free-streaming phase.  We find that these observables generically exhibit acoustic oscillations at detector separations that are within the sound horizon, as well as large distance asymptotic tails that carry information about the initial state and the dynamics during the hydrodynamic phase.   In the Gaussian approximation, the energy correlator only receives contributions from the phonon modes, while the angular momentum detectors are sensitive to both phonon and vortex modes.   The correlation functions exhibit singularities when detectors are nearly coincident or their separation approaches the sound horizon.  However, while also generic, these sharp features at special kinematic points are sensitive to modes of arbitrarily short wavelength, and therefore lie outside the regime of validity of the hydrodynamic description employed in this paper.

The conformal fluid, $c_s^2=1/3$, is treated in sec.~\ref{sec:conformal}.   In this case, the action is Weyl invariant, and the fluctuations around the Milne flow evolve as they would around a static fluid on $\mathbb{R}\times\Hthree$.   Thus, the detector correlators are well defined without a quench.   We compute them for the perfect fluid and for the superfluid, for various choices of the initial state.   These include the case of non-zero temperature, where the phonons are in the Gibbs state generated by conformal time translations and the vortex modes are in a Gaussian state with the same distribution of momenta as if they were in thermal equilibrium.   When the phonons start in the ground state, the superfluid two-point function on $\mathbb{R}\times\Hthree$ has a closed form in position space.   It analytically continues to $\mathbb{R}\times S^3$, up to a sum over images, where it describes the large charge, finite energy CFT state.   Placing the detectors at null infinity, and integrating over their null direction, the analytically continued two-point function reproduces the energy correlator of ref.~\cite{Cuomo:2025pjp}, in a representation where the collinear limit can be extracted analytically.

Finally, we note in passing, in sec.~\ref{sec:2D}, that for a broad class of initial states, the large rapidity limit of the detector correlators in sec.~\ref{sec:detectors} (as well as some of the $c_s^2=1/3$ results later presented in sec.~\ref{sec:conformal}) has the same form as the Green's functions of a quantum field theory living on the celestial sphere $S^2=\partial\Hthree$.    This seems to fit with results in~\cite{deBoer:2003vf,Cheung:2016iub}, which employed the same hyperbolic slicing of Minkowski spacetime to relate four-dimensional flat space physics to two-dimensional correlators on the celestial sphere.

The paper is organized as follows.   In the next section we review the fluid effective theory, the Milne flow and harmonic analysis on $\Hthree$.   In sec.~\ref{sec:quant} we quantize the hydrodynamic fluctuations and obtain their correlators in the Gaussian state.   In sec.~\ref{sec:detectors} we define the detectors, construct the effective theory of the quench and compute the energy and angular momentum correlators.   While the results of sec.~\ref{sec:detectors} are presented for quantum perfect fluids, at the order we work to they are valid also in the superfluid case (in the canonical ensemble) by dropping vortex contributions, i.e. setting $\kappa_T(\nu)=0$ in  every formula where it appears.  Sec.~\ref{sec:conformal} is devoted to the conformal fluid and to the comparison with the superfluid large charge results.   We conclude with a summary and a discussion of open directions.

\section{Preliminaries}

\subsection{Fluid EFT}
\label{sec:fluideft}
We employ the action formulation of ideal hydrodynamics developed in~\cite{Dubovsky:2005xd,Dubovsky:2011sj}. In the continuum, large volume limit, the kinematics of a generic state of bulk matter can be parametrized by a set of three scalar fields $\phi^I(x)$, $I=1,2,3$ that map a given spacetime point $x^\mu$ in the ``lab'' (Euler) frame to the point $\phi^I$ that labels a comoving (Lagrange) infinitesimal volume element.  

 What distinguishes ideal fluids from other materials (e.g. solids) is the set of global symmetries acting on $\phi^I$ and their pattern of symmetry breaking by the order parameter $\langle \phi^I(x)\rangle\neq 0$ that specifies a given solution of the classical equations of motion.    In particular, for the ideal fluid, in which there are no dissipative (viscous) forces, there is zero energy cost to performing deformations that can reconfigure the fluid elements without changing the overall volume, so by definition the dynamics is invariant under volume preserving diffeomorphisms (SDiffs) 
\begin{eqnarray}
\phi^I(x)\mapsto {\hat\phi}^I(\phi(x)), & \mbox{det}{\partial {\hat\phi}^J\over \partial \phi^I}\equiv 1
\end{eqnarray}
acting on Lagrange space.

In addition, the action can be taken to be invariant under spacetime diffeomorphisms acting on $x^\mu$, provided that the background metric $g_{\mu\nu}(x)$ transforms in the usual way and the fields $\phi^I(x)$ are spacetime scalars.   Even though in this paper we do not consider the case of dynamical gravity coupled to the fluid, in the course of our analysis we will want to introduce several coordinate systems in which either the observables or the hydrodynamic equations we quantize have a simple form, so it is useful to retain spacetime diff invariance at the level of the action.   

Both the spacetime and internal symmetries are in general broken spontaneously by a background  $\langle \phi^I(x)\rangle\neq0$ and its associated four-velocity field ${\bar u}^{\mu}(x)=\langle u^\mu(x)\rangle$, defined such that $\phi^I$ is comoving with the flow, i.e. $u^\mu\partial_\mu \phi^I=0$.  As an example, if the fluid is at rest in flat spacetime, we can identify the Lagrange coordinate of the background with Cartesian spatial coordinates in the fluid's rest frame, $\langle \phi^I\rangle =x^I$, in which case Poincar\'e spacetime symmetry and SDiff internal transformations are broken to a diagonal subgroup consisting of spatial rotations and translations.   The pattern of spontaneous symmetry breaking implies that the low energy spectrum contains gapless Goldstone modes corresponding to both longitudinal (phonon) excitations with linear dispersion relation $\omega_L({\vec k})=c_s |{\vec k}|$ and transverse (vortex) modes with degenerate spectrum $\omega_T({\vec k})=0,$ as a result of the non-linearly realized SDiffs.

For a fluid flowing in a fixed background spacetime, the most general EFT is one that contains all possible local operators constructed from  $\phi^I(x)$, $g_{\mu\nu}(x)$ that are invariant under spacetime diffs as well as the internal SDiffs acting on the spacetime scalars $\phi^I(x)$, organized as an expansion in the number of derivatives acting on the fields.    In what follows, it is convenient to generalize the volume form on Lagrange space to 
\begin{equation}
\Omega_{IJK} = \omega(\phi)\epsilon_{IJK},
\end{equation}
where $\omega(\phi)$ is a fixed positive function of $\phi^I$, whose form we will eventually choose to simplify the equations of motion for the hydrodynamic fluctuations about the classical background flow we consider below.    We can think of $\omega(\phi)$ as a spurion field for SDiffs, such that if we pretend that the action is a functional of $\phi^I(x)$, $g_{\mu\nu}(x),$ and $\omega(\phi)$ which is invariant under \emph{arbitrary} internal diffs $\phi^I\mapsto {\hat\phi}^I(\phi)$, with $\omega(\phi)$ transforming as a tensor density, $\omega(\phi)\mapsto {\hat\omega}({\hat \phi})=\mbox{det}\left({\partial{\hat\phi}\over \partial\phi}\right)^{-1} \omega(\phi)$, then the action will be SDiff invariant once we make a fixed choice for the functional form of $\omega(\phi)$.    Using the generalized volume form to build invariants, the action at the lowest, two-derivative, level depends on $\phi^I$ through the combination 
\begin{equation}
B=\omega^2(\phi) \mbox{det} B^{IJ},
\end{equation}
where $B^{IJ}=g^{\mu\nu}\partial_\mu \phi^I \partial_\nu \phi^J$ is the induced inverse metric on Lagrange space.  To leading order in the derivative expansion, a generic ideal fluid is then described by the classical action
\begin{equation}
\label{eq:s}
S=\int d^4x\sqrt{-g}\;F(B).
\end{equation}

 The function $F(B)$ in Eq.~(\ref{eq:s}) is not determined by any of the symmetries of the EFT, but is rather an input needed to define the theory.   It encodes the fluid equation of state, as can be easily verified by computing the energy-momentum tensor, which has the form expected for an ideal fluid 
\begin{equation}
T^{\mu\nu} = {2\over \sqrt{-g}} {\delta S\over\delta g_{\mu\nu}(x)} = (\rho+p) u^\mu u^\nu + p g^{\mu\nu},
\end{equation}
where the comoving energy density is $\rho =-F(B)$, the enthalpy density is $w=\rho+p=-2 B F'(B)$ (so that $p$ can be identified with the pressure of the fluid).   The four-velocity $u^\mu$ in terms of the field $\phi^I$ is defined to be
\begin{equation}
\label{eq:u}
\sqrt{B} u^\mu = -{1\over 3!}{1\over\sqrt{-g}} {\epsilon^{\mu\nu\rho\sigma}}\Omega_{IJK} \partial_\nu\phi^I \partial_\rho\phi^J \partial_\sigma\phi^K,
\end{equation}
with $\epsilon^{0123}=-1$, which implies off-shell that $\phi^I$ is co-moving with the flow, $u^\mu\partial_\mu \phi^I=0$.    The classical equations of motion obtained by varying the action with respect to $\phi^I$ are then exactly equivalent to the usual relativistic Euler equations for $u^\mu,\rho,p$ that follow from energy-momentum conservation, as one would expect for a classical fluid.   In addition to $\nabla_\mu T^{\mu\nu}=0$, the theory also admits a topological current $J^\mu = \sqrt{B} u^\mu$, which is conserved off-shell.   Following~\cite{Soper2008CFT}, we interpret $n=\sqrt{B}$ as the comoving density of fluid elements, and $J^\mu$ as a particle number current that tracks the flow of fluid constituents\footnote{Ref.~\cite{Dubovsky:2011sj} instead proposes to identify $J^\mu$ in the classical theory with the \emph{entropy current} of the fluid, whose off-shell conservation naturally reflects the absence of dissipation in the ideal hydrodynamic limit.  In this paper, we choose to interpret Eq.~(\ref{eq:s}) as a low-energy $T=0$ theory resulting from integrating out unspecified short-distance quantum fluctuations only, rather than as a classical EFT resulting from thermal fluctuations, so we find it more natural to identify $J^\mu$ with particle number rather than entropy flow.}.

\subsection{Milne flow and its hydrodynamic fluctuations}
\label{sec:mf}

\begin{figure}[t]
\centering
\includegraphics[width=0.75\textwidth]{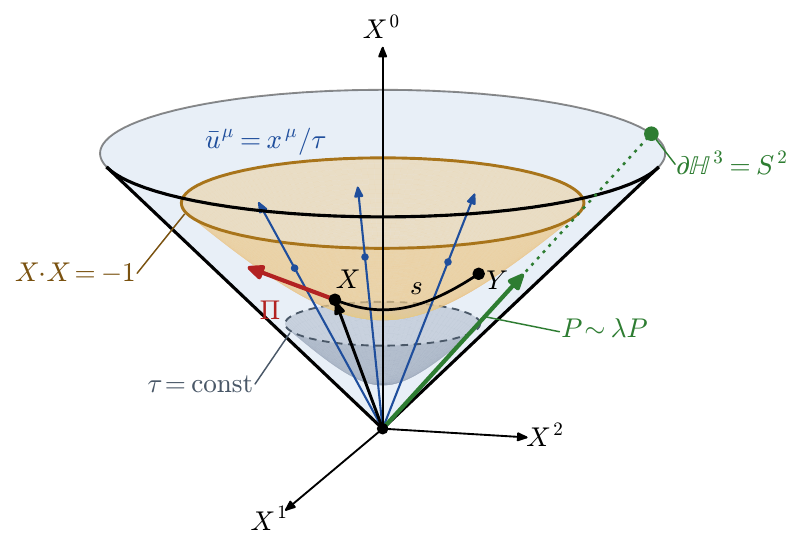}
\caption{Milne flow and the embedding space description of $\Hthree$, with one spatial dimension suppressed.   The unit hyperboloid $X\cdot X=-1$ sits inside the forward lightcone of the embedding space, which is identified with the physical Minkowski spacetime through $x^\mu=\tau X^\mu$:  the surfaces of constant $\tau$ are rescaled copies of $\Hthree$, and the flow lines of the Milne background, ${\bar u}^\mu=x^\mu/\tau$, are the rays from the origin through the points $X\in\Hthree$ that label the fluid elements.   Vectors $\Pi$ tangent to $\Hthree$ at $X$ satisfy $X\cdot\Pi=0$, the geodesic distance $s$ between $X$ and $Y$ is given by $\cosh s=-X\cdot Y$, and points on the conformal boundary $\partial\Hthree=S^2$ correspond to null rays $P\sim\lambda P$ on the lightcone.}
\label{fig:embedding}
\end{figure}

As a simple toy model for understanding the quantum properties of hydrodynamic fluctuations in an expanding fluid, we will quantize Eq.~(\ref{eq:s}) around the $O(3)$ (and scale) invariant flow defined by the three-velocity field 
\begin{equation}
\label{eq:milnev}
{\vec v}({\vec x},t) = {{\vec x}\over t},
\end{equation}
in some fixed Lorentz frame $x^\mu=(x^0=t,{\vec x})$.    This velocity profile, known as Milne flow, describes outward radial expansion centered at ${\vec x}=0$, and is a 3D version of the boost invariant Bjorken flow~\cite{Bjorken:1982qr} commonly studied in the literature on relativistic heavy ion physics.  It is in fact a solution of the relativistic Euler equations whose four-velocity ${\bar u}^\mu = x^\mu/\tau,$ with $\tau=\sqrt{t^2-{\vec x}^2}$, is inertial, ${\bar a}^\mu = {\bar u}^\nu\nabla_\nu {\bar u}^\mu =0$, provided that the comoving pressure ${\bar p}$ is spatially homogeneous in the instantaneous rest frame of the fluid, ${\bar p}={\bar p}(\tau)$, in which case so is the energy density ${\bar \rho}(\tau)$, which evolves as
\begin{equation}
{d\over d\tau} {\bar \rho} + {3\over \tau} ({\bar\rho}+{\bar p})=0
\end{equation}
as a consequence of the Euler equations.    For example, for $F(B)\propto B^{1+c_s^2\over 2}$, with $c_s^2$ constant, we have $p=c_s^2 \rho,$ and ${\bar\rho}(\tau) = \rho_0 \left({\tau_0\over\tau}\right)^{3(1+c_s^2)}$, for some initial time $\tau=\tau_0$.

Alternatively, it is useful to describe the Milne flow directly in comoving coordinates $(\tau,X^I)$, in which the fluid is locally at rest.   The comoving coordinates are related to the Minkowski frame as $x^0=\tau\sqrt{1+{\vec X}^2}, x^i =\tau X^I$, with ${\vec X}^2 = \delta_{IJ} X^I X^J$.   In comoving coordinates, the flow can be viewed as an open (hyperbolic constant-$\tau$ slices) Friedmann-Robertson-Walker cosmological model, in the $G_N\rightarrow 0$ limit, with scale factor $a(\tau)\propto \tau$, such that the flat spacetime metric takes the form
\begin{equation}
ds^2=-d\tau^2+\tau^2d\ell^2_{\Hthree},
\end{equation}
where $d\ell^2_{\Hthree}$ is the metric on hyperbolic three-space $\Hthree$ with unit radius,
\begin{equation}
d\ell^2_{\Hthree}=h_{IJ} dX^I dX^J= d{\vec X}^2 - {({\vec X}\cdot d{\vec X})^2 \over 1 + {\vec X}^2}.
\end{equation}
 The comoving coordinates $(\tau,X^I)$ describe the geometry inside the forward lightcone centered at $x^\mu=0$ in Minkowski spacetime, which is the region that the expanding fluid fills out as it evolves in time.   Thus the flow in Eq.~(\ref{eq:milnev}) is actually invariant under the  $O(3,1)$ isometries of Minkowski spacetime, acting non-linearly on $\Hthree$ and linearly as Lorentz transformations in the original Minkowski coordinates $x^\mu$.  See fig.~\ref{fig:embedding}.

The discussion above gives the Milne flow as viewed in Euler space.  In Lagrange space, the background solution is described by comoving coordinates ${\bar\phi}^I=X^I$ which line up with the coordinates on the unit hyperboloid.  In these coordinates, the flow satisfies ${\bar B}^{IJ} = {1\over\tau^2} h^{IJ},$ and ${\bar B}=\tau^{-6}\omega^2(\phi) h^{-1},$ with $h=\mbox{det} h_{IJ}$.   Given that ${\bar \rho}(\tau)=-F({\bar B})$ is spatially homogeneous in the comoving frame, we choose the Lagrange space volume form to be
\begin{equation}
\omega(\phi) = \tau_0^3  \sqrt{h},
\end{equation}
and therefore ${\bar B} = (\tau_0/\tau)^6$ is independent of $X^I$.

To describe hydrodynamic fluctuations, we expand the scalars $\phi^I(x)$ about the hyperbolic coordinates ${\bar\phi}^I=X^I$ at the level of Eq.~(\ref{eq:s}).   It is useful to define the perturbations such that they correspond to tangent vectors on the constant-$\tau$ hypersurfaces orthogonal to the background flow.   We therefore treat the hydrodynamic fluctuations as functions $\pi^I(\tau,X)$ of the background coordinates, such that the full non-linear flow $\phi^I(\tau,{\bar\phi})$ is given by the exponential map generated by $\pi^I,$
\begin{equation}
\label{eq:exp}
\phi^I(\tau,X) = e^{\pi^J(\tau,X)\partial_J} {\bar\phi}^I=X^I+ \pi^I + {1\over 2} \pi^J\partial_J \pi^I+\cdots,
\end{equation}
in which case $\pi^I(\tau,X)$ transforms vectorially under diffs of the form  $(\tau,X^I)\mapsto (\tau,{\hat X}^I(X))$.  
Inserting $\phi^I(\tau,X)$ into Eq.~(\ref{eq:s}), the action at quadratic order in the hydrodynamic fluctuations is given by
\begin{equation}
\label{eq:Spi2}
S_2 = {1\over 2} \int  d\tau\int_{\Hthree} d^3 {\vec X} \sqrt{h} \tau^3\left[({\bar\rho}+{\bar p}) \tau^2 h_{IJ} {\dot \pi}^I {\dot \pi}^J -  \overline{\frac{dp}{d\ln n}}(\nabla\cdot{\vec \pi})^2\right],
\end{equation}
where the divergence is $\nabla\cdot{\vec\pi}=\omega^{-1} \partial_I(\omega \pi^I)={1\over\sqrt{h}} \partial_I(\sqrt{h} {\pi}^I)$ and, for a differentiable equation of state, $dp/d\ln n=(\rho+p)\cs^2$, with $c_s^2 = d{p}/d{\rho}$.   Beyond quadratic order, the expansion of Eq.~(\ref{eq:s}) in powers of the $\pi^I$ field has an infinite tower of interaction terms constructed out of $\pi^I$ and two spacetime derivatives, with coefficients that depend on derivatives of $F({\bar B})$.

For $F(B)\propto B^{(1+c_s^2)/2}$ the dependence on the background takes a simple form in terms of the conformal time variable $\eta=\ln\tau/\tau_0$.   Eq.~(\ref{eq:Spi2}) becomes
\begin{equation}
\label{eq:Spi2eta}
S_2 = {1\over 2} \int d\eta\int_{\Hthree} d^3 {\vec X} \sqrt{h}\, {\hat w}(\tau)\left[h_{IJ}\, \partial_\eta \pi^I \partial_\eta \pi^J - c_s^2(\nabla\cdot{\vec \pi})^2\right],
\end{equation}
with
\begin{equation}
\label{eq:what}
{\hat w}(\tau)\equiv({\bar\rho}+{\bar p})\tau^4\propto\tau^{1-3c_s^2}.
\end{equation}
The same is true of the interaction terms, which consist of the same function ${\hat w}(\tau)$ times a series of monomials in  $\partial_\eta\pi^I$ and $\nabla_I\pi^J$, with no additional dependence on $\tau$.   The dimensionless factor ${\hat w}(\tau)$ then plays the same role as $w_0$ in refs.~\cite{Endlich:2010hf,Goldberger:2025mgb}, such that loop corrections are suppressed by powers of $1/{\hat w}$ if ${\hat w}(\tau)\gg 1$.   

\subsection{Embedding space and harmonics on $\Hthree$}
\label{sec:harmonics}
Given the form of the quadratic action, it is natural to decompose the fluctuations into $L$ and $T$ modes relative to the divergence operator on ${\Hthree}$,
\begin{equation}
\pi^I=\pi^I_L + \pi^I_T,
\end{equation}
with $\nabla\cdot{\vec\pi}_T=0$.   In turn, it is convenient to expand the phonon and vortex fields in a basis of spin-1 longitudinal and transverse vector harmonics on hyperbolic space.   Relevant aspects of harmonic analysis on $\Hthree$ can be found in refs.~\cite{Camporesi:1994ga, alma991053637979706532}, which are  most transparently expressed in the so-called embedding space formulation familiar in the AdS/CFT literature.    Here we briefly review and collect the necessary results, which are part of the general framework developed in ref.~\cite{Costa:2014kfa} in order to evaluate tree-level Witten diagrams for symmetric tensor fields in the context of the AdS/CFT correspondence.

In the embedding space description, we start with the definition of $\Hthree$ as the quadric surface $X\cdot X = \eta_{MN} X^M X^N = -1$ , ($X^0>0$), embedded in a 4D Minkowski spacetime with coordinates $X^M$, $M=0,1,2,3$, and metric $ds^2 = \eta_{MN} dX^M dX^N$ (see fig.~\ref{fig:embedding}).    In this description, the conformal boundary of hyperbolic space is reached by scaling $X^M\rightarrow \lambda X^M$ with $\lambda\rightarrow\infty$ a positive constant.   Therefore, the boundary consists of null 4-vectors $P^A,$ $P^2=0$ subject to the equivalence relation $P^A\sim\lambda P^A$ for $\lambda$ an arbitrary scale factor.   The geodesic distance $s$ between points $X_{1,2}\in\Hthree$ is given by $\cosh s = -X_1\cdot X_2$.

We choose conventions such that the volume measure for integrals over the bulk of $\Hthree$ is
\begin{equation}
\int_{\Hthree}dX \equiv \int d^4X\,\delta(X^2+1)\theta(X^0)=\tfrac12\int\!\sqrt{ h}\,d^3{\vec X},
\end{equation}
and over the boundary $\partial \Hthree$ as
\begin{equation}
\int_{\partial\Hthree} dP \equiv \int {d^4 P\over\mbox{vol}(\mathbb{R}^+)} \delta(P^2)\theta(P^0),
\end{equation}
where we divide by the volume of the gauge group $P\sim \lambda P$, $\lambda\in\mathbb{R}^+$ using the Faddeev-Popov procedure.    We define the embedding space Dirac delta $\delta_{\Hthree}(X,Y)$ relative to the volume $\int_{\Hthree} dX$, and therefore, in terms of intrinsic coordinates,
\begin{equation}
\delta_{\Hthree}(X,Y)=2 {{\delta^3}({\vec X}-{\vec Y})\over\sqrt{h}}.
\end{equation}

A tensor field tangent to $\Hthree$ is the restriction of a Minkowski tensor $T^{MN\cdots}(X)$ satisfying a transversality condition $X_M T^{MN\cdots}(X)=0$ on all indices, while the intrinsic covariant derivative is represented in the embedding space language by the projection of the ordinary partial derivative acting on such tensors,
\begin{equation}
\nabla_M T^{NP\cdots}(X) \equiv  h_M{}^Q h^N{}_R h^P{}_S \partial_Q T^{RS\cdots}(X),
\end{equation}
where the induced metric on $\Hthree$ is $h_{MN}(X)=\eta_{MN}+ X_M X_N$.    The Laplacian acting on scalars is $\nabla^2 f(X) = h^{MN}\partial_N(h_M{}^P\partial_P f(X))$ and $\nabla^2 V^M = h^{RS} \nabla_R \nabla_S V^M$ on vectors.   It follows that functions of the form $(-X\cdot P)^{-\Delta},$ with $P\in\partial\Hthree$ (Helgason ``plane-waves''~\cite{alma991053637979706532}) are eigenfunctions of the scalar Laplacian.   Of these, the principal series representations, $\Delta=1+i\nu,$ ($\nu>0$) form a complete orthogonal set of plane wave normalized eigenfunctions.

 In particular, we define normalized scalar harmonics as 
\begin{equation}
K_\nu(X,P) = {\nu\over\pi} {1\over (-X\cdot P)^{1+i\nu}}
\end{equation}
with $\nabla^2 K_\nu(X,P) = -(1+\nu^2) K_\nu(X,P),$ and an associated bi-harmonic function
\begin{equation}
\Omega_\nu(X,Y) = \int_{\partial\Hthree} dP K_\nu(X,P) [K_\nu(Y,P)]^* = {2 \nu \sin\nu s\over \pi\sinh s},
\end{equation}
which we sometimes write as $\Omega_\nu(X,Y)=\Omega_\nu(s)$.  Then the harmonics are normalized relative to the inner product $\langle f|g\rangle \equiv \int_{\Hthree} dX f(X)^{*} g(X)$ as
\begin{equation}
\langle P,\nu| P',\nu'\rangle = (2\pi) \delta(\nu-\nu') \delta_{\partial\Hthree}(P,P'),
\end{equation}
and satisfy the completeness relation
\begin{equation}
\int_0^\infty {d\nu\over 2\pi} \Omega_\nu(X,Y) = \delta_{\Hthree}(X,Y).
\end{equation}
 
 We will also need to make use of the spin-1 harmonics.   The longitudinal harmonic is proportional to the gradient of the scalar harmonic defined above
 \begin{equation}
K^M_{\nu_L}(X,P) = {\nabla^M K_{\nu}(X,P)\over 1+i\nu} = {\nu\over \pi} {P^M + X^M (X\cdot P)\over (-X\cdot P)^{2+i\nu}},
 \end{equation}
 such that
 \begin{eqnarray}
\nabla^2 K^M_{\nu_L}(X,P) &=& - (3+\nu^2) K^M_{\nu_L}(X,P),\\
\nabla^M (\nabla\cdot K_{\nu_L}(X,P))&=&-(1+\nu^2) K^M_{\nu_L}(X,P).
 \end{eqnarray}
 These  harmonics have been normalized such that 
 \begin{equation}
\langle P,\nu_L| P',\nu'_L\rangle = \eta_{MN}\int_{\Hthree} dX  [K^M_{\nu_L}(X,P)]^* [K^N_{\nu'_L}(X,P')]= (2\pi) \delta(\nu-\nu') \delta_{\partial\Hthree}(P,P').
 \end{equation}
As in the scalar case, we have an  $L$-sector bi-harmonic function,
 \begin{equation}
 \Omega^{MN}_{\nu_L}(X,Y) = \int_{\partial\Hthree} dP K^M_{\nu_L}(X,P) \left[K^N_{\nu_L}(Y,P)\right]^*={1\over 1+\nu^2} \nabla_X^M\nabla_Y^N\Omega_\nu(X,Y), 
\end{equation}
 which satisfies the completeness relation
 \begin{equation}
 \label{eq:Lcomp}
\int_0^\infty {d\nu\over 2\pi} \Omega^{MN}_{\nu_L}(X,Y) = +\nabla^M_X \nabla^N_Y G(X,Y)\equiv \delta_L{}^{MN}(X,Y),
 \end{equation}
 where $G(X,Y)$ is the Green's function of the scalar Laplacian, $\nabla^2_X G(X,Y) = -\delta_{\Hthree}(X,Y)$.  Notice that the quantity $\delta_L{}^{MN}(X,Y)=\nabla^M_X \nabla^N_Y G(X,Y)$ is the identity operator on the space of longitudinal harmonics, as can be easily verified.   
 
 For the transverse spin-1 sector, the harmonics are fixed up to normalization by the requirements of transversality to $X^M$ and to $P_A$ as well as homogeneity in $P\sim\lambda P$.    We normalize these harmonics according to 
 \begin{equation}
K_{\nu_T}^M{}_A(X,P) = {(1+\nu^2)^{1/2}\over \pi} {P^M X_A-\delta^M{}_A (X\cdot P)\over (-X\cdot P)^{2+i\nu}},
 \end{equation}
 with 
 \begin{equation}
 \nabla^2 K_{\nu_T}^M{}_A(X,P)\sim-(2+\nu^2)  K_{\nu_T}^M{}_A(X,P),
 \end{equation}
 where in this equation, ``$\sim$'' means that the RHS equals the LHS up to terms that vanish when dotted into $P_A$ or $P'_B$.  With this choice of normalization, the orthogonality relation for $\langle X,M|P,A,{\nu}_T\rangle=K_{\nu_T}^M{}_A(X,P)$ reads
 \begin{equation}
\langle P,A,\nu_T|P',B,\nu'_T\rangle \sim (2\pi)\delta(\nu-\nu')  \delta_{\partial\Hthree}(P,P')\eta_{AB}.
 \end{equation}
The $T$ sector bi-harmonic
\begin{equation}
 \Omega^{MN}_{\nu_T}(X,Y) = \eta^{AB} \int_{\partial\Hthree} dP  K_{\nu_T}^M{}_A(X,P) \left[K_{\nu_T}^N{}_B(Y,P)\right]^*
\end{equation}
 satisfies the completeness relation
 \begin{equation}
\int_0^\infty {d\nu\over 2\pi} \Omega^{MN}_{\nu_T}(X,Y) =h^{MN}(X)\delta_{\Hthree}(X,Y)-\delta_L{}^{MN}(X,Y)\equiv  \delta_T{}^{MN}(X,Y).
\end{equation}
 On the RHS, $\delta_T{}^{MN}(X,Y)$ is the projection operator on the space of transverse spin-1 harmonics, which together with $\delta^{MN}_L(X,Y)$ defined in Eq.~(\ref{eq:Lcomp}) gives the decomposition of the identity on the space of vector fields on $\Hthree$, 
 \begin{equation}
\delta^M{}_N(X,Y)=h^M{}_N(X)\delta_{\Hthree}(X,Y)=\delta_T^M{}_N(X,Y)+\delta_L^M{}_N(X,Y).
 \end{equation} 
 
For future reference, we note that both $\Omega^{MN}_{\nu_L}(X,Y)$ and $\Omega^{MN}_{\nu_T}(X,Y)$ can be expressed in terms of derivatives of the scalar bi-harmonic $\Omega_\nu(X,Y)$.  Defining the tensors
 \begin{eqnarray}
 \nonumber
\hh^{MN} = h^{MA}(X) \eta_{AB} h^{BN}(Y), & X_Y{}^M=X^M+(X\cdot Y) Y^M, & Y_X{}^M=Y^M+(X\cdot Y) X^M,\\
 \end{eqnarray}
 one can show that 
\begin{align}
\Omega^{MN}_{\nu_L}(X,Y)&=\frac{1}{1+\nu^2}\Big[-\Omega'_\nu\,\hh^{MN}+\Omega''_\nu\,Y_X^MX_Y^N\Big]=\frac{\nabla_X^M\nabla_Y^N\Omega_\nu}{1+\nu^2},\label{eq:OmL}\\
\Omega^{MN}_{\nu_T}(X,Y)&=\frac{1}{\nu^2}\Big[\big((1+\nu^2)\Omega_\nu+z\,\Omega'_\nu\big)\hh^{MN}-\big(2\Omega'_\nu+z\,\Omega''_\nu\big)Y_X^MX_Y^N\Big],\label{eq:OmT}
\end{align}
 where $'$ denotes the derivative with respect to $z=\cosh s = -X\cdot Y$.
 
 \section{Quantization}
 \label{sec:quant}
 We quantize the fluid by choosing a state $|\psi_0\rangle$ in which the field operator $\phi^I(x)$ has a non-zero expectation value ${\bar\phi^I}=\langle \phi^I(x)\rangle=X^I=x^i/\sqrt{t^2-{\vec x}^2}$ corresponding to the Milne flow defined above in sec.~\ref{sec:mf}.     We work in the Heisenberg picture, evolving the operators with the Hamiltonian that generates translations in the time coordinate $\tau=\sqrt{t^2-{\vec x}^2}$ that is co-moving with the Milne background, and employ canonical quantization, so that 
 \begin{equation}
[\phi^I(\tau,{\vec X}),P_J(\tau,{\vec Y})]=i\delta^I_J {\delta^3({\vec X}-{\vec Y})\over\sqrt{h}},
 \end{equation}
 where $P_I = h^{-1/2}\,\delta S/\delta {\dot \phi^I}$ is the canonical momentum conjugate to $\phi^I(\tau,{\vec X})$, normalized to transform as a covector on $\Hthree$.

  As in our previous paper~\cite{Goldberger:2025mgb}, we choose a state that is  far from the vacuum of the quantum theory but behaves semi-classically, at least for short times near an initial hypersurface $\tau=\tau_0$.    Thus we consider a state that  is a minimum uncertainty wavepacket for the canonical pair $(\phi^I,P_J)$, centered at the expectation value ${\bar\phi}^I=X^I$ corresponding to the Milne flow.   For notational simplicity, we omit the time argument $\tau$ on operators evaluated at $\tau=\tau_0$, so we write $\phi^I(\tau_0,{\vec X})=\phi^I({\vec X})$, $P_I({\vec X})=P_I(\tau_0,{\vec X})$ and so on.   Working in the Schr\"odinger functional representation in the $\phi^I({\vec X})$ eigenbasis (so that the canonical momentum operator at $\tau_0$ is represented by $P_I({\vec X})=-i\delta/\delta{\phi^I}({\vec X})$, with the functional derivative defined covariantly, $\delta\phi^I({\vec X})/\delta\phi^J({\vec Y})=\delta^I{}_J\delta^3({\vec X}-{\vec Y})/\sqrt{h}$),  the state is
 \begin{eqnarray}
 \label{eq:psi}
 \nonumber
\Psi_0[\phi^I(X)]\equiv\langle \phi^I|\psi_0\rangle={\cal N} \exp\left[-{1\over 2} \int_{\Hthree} \sqrt{h({\vec X})} d^3{\vec X} \sqrt{h({\vec Y})} d^3{\vec Y} \Delta\phi^I ({\vec X})K_{IJ}({\vec X},{\vec Y}) \Delta\phi^J({\vec Y})\right],\\
 \end{eqnarray}
 where $\Delta\phi^I({\vec X})=\phi^I({\vec X})-{\bar\phi}^I$, the kernel $K_{IJ}({\vec X},{\vec Y})=K_{JI}({\vec Y},{\vec X})$ is a positive definite, real invertible bi-tensor on $\Hthree$, and ${\cal N}$ is chosen so that the state is normalized, $\langle\psi_0|\psi_0\rangle=1$.  
 
In addition, we will make the simplifying assumption that the state $|\psi_0\rangle$ is a singlet of the $O(3,1)$ isometry group of the background flow.   In the embedding space language, an isometry $\Lambda\in O(3,1)$  acts linearly $X^M\rightarrow \Lambda^M{}_N X^N$, so that the $O(3,1)$ invariant kernel is the projection of a 4D tensor $K_{MN}(X,Y)$ satisfying
 \begin{equation}
K^{MN}(\Lambda X, \Lambda Y) = \Lambda^M{}_P K^{PQ}(X,Y) \Lambda^N{}_Q.
 \end{equation}
It is then not difficult to show that the most general $O(3,1)$ invariant $K_{MN}$ can be written in the ``split representation,'' i.e., as a linear combination of the bi-harmonics introduced in sec.~\ref{sec:harmonics},
  \begin{equation}
K^{MN}(X,Y) =\int_0^\infty {d\nu\over 2\pi} \left[\kappa_L(\nu)\Omega^{MN}_{\nu_L}(X,Y) + \kappa_T(\nu)\Omega^{MN}_{\nu_T}(X,Y) \right],
 \end{equation}
 where the scalar functions $\kappa_{L,T}(\nu)$ are not fixed by the symmetries of hyperbolic space, but are rather inputs into the results we obtain below.

In the state defined in Eq.~(\ref{eq:psi}), we have $\tau=\tau_0$ expectation values $\langle \Delta \phi^I\rangle = \langle P_I({\vec X})\rangle=0$.  More generally, expectation values of strings of composite operators at $\tau=\tau_0$, constructed out of $\phi^I$ and $P_I=-i\delta/\delta\phi^I$, are given as a Gaussian path integral over fields at $\tau=\tau_0$, of the form 
  \begin{equation}
\langle A({\vec X}) B({\vec Y})\cdots \rangle = \int D\phi^I({\vec Z})  \Psi_0^*[\phi({\vec Z})]A({\vec X}) B({\vec Y}) \cdots \Psi_0[\phi({\vec Z})].
 \end{equation}
 In particular (for $K_{IJ}$ real valued), the initial time two-point functions of the canonical variables are
 \begin{eqnarray}
\langle \Delta \phi^I({\vec X})\Delta\phi^J({\vec Y})\rangle &=& {1\over 2} [K^{-1}]^{IJ}({\vec X,Y}), \\
 \langle \Delta \phi^I({\vec X}) P_J({\vec Y})\rangle &=&  {i\over 2}\delta^I{}_J {\delta^3({\vec X}-{\vec Y})\over \sqrt{h}} ,\\
 \langle P_I({\vec X}) P_J({\vec Y})\rangle &=& {1\over 2} K_{IJ}({\vec X},{\vec Y}).
 \end{eqnarray}

To determine the Wightman functions away from the $\tau=\tau_0$ hypersurface, we solve the Heisenberg equations of motion for $(\phi^I,P_J)$.     We work to leading (quadratic) order in the fluctuations, which evolve according to the equations of motion that result from Eq.~(\ref{eq:Spi2}),
\begin{equation}
\label{eq:pieom}
\tau^{-3}\partial_\tau \left[m(\tau) {\dot{\vec\pi}}\right] = c_s^2 \left({\bar\rho}+{\bar p}\right)\nabla (\nabla\cdot{\vec\pi}),
\end{equation}
where $m(\tau)\equiv ({\bar\rho}+{\bar p}) \tau^5$ and we have assumed a linear equation of state $p=c_s^2\rho$ (constant speed of sound).  To solve this equation, we promote $\pi^I(x)$ to an embedding space vector field $\Pi^M(\tau, X)$, $X\cdot \Pi=0$, and decompose into $L$ and $T$ modes  $\Pi^M=\Pi^M_L+\Pi^M_T,$ which we expand into their respective harmonics
\begin{eqnarray}
\Pi^M_L(\tau,X) &=& \int_0^\infty{d\nu\over 2\pi}\int_{\partial\Hthree} dP\, \Pi_L(\tau,\nu,P)  K^M_{\nu_L}(X,P),\\
\Pi^M_T(\tau,X) &=& \int_0^\infty{d\nu\over 2\pi}\int_{\partial\Hthree} dP\, \Pi^A_T(\tau,\nu,P)  K_{\nu_T}^M{}_A(X,P).
\end{eqnarray}
Inserting these into Eq.~(\ref{eq:pieom}), the expansion coefficients satisfy the differential equations
\begin{eqnarray}
\tau^{-3}\partial_\tau \left[m(\tau) {\dot \Pi_L(\tau,\nu,P)}\right]  &=& -  c_s^2 ({\bar\rho}+{\bar p})(1+\nu^2)\Pi_L(\tau,\nu,P),\\
\partial_\tau \left[m(\tau) {\dot \Pi^A_T(\tau,\nu,P)}\right]  &=& 0,
\end{eqnarray}
whose solutions for constant $c_s^2$ are elementary. 

 In the phonon sector, the wave equation is that of a damped oscillator in the conformal time variable $\eta=\ln\tau/\tau_0$, with frequency $\epsilon_\nu \equiv c_s\sqrt{1+\nu^2}$ and damping term $-2\alpha_0\equiv 1-3 c_s^2$, attributable to a combination of the Hubble friction induced by the Milne background, balanced by the fluid's own inertia.    The non-zero gap in $\epsilon_\nu\geq c_s$ at $\nu=0$ is due to the negative curvature of $\Hthree$, which acts as an infrared cutoff on the field theory~\cite{Callan:1989em}.  In the $\tau$ variable, the modes are proportional to $\tau^{\alpha_\pm},$ with  $\alpha_\pm=\alpha_0 \pm i \beta_\nu,$ 
\begin{eqnarray}
 \beta_\nu\equiv\sqrt{\cs^2(1+\nu^2)-\alpha_0^2}.
\end{eqnarray}
Therefore, in terms of the initial value of  the fluctuation $\Pi_L$ and of the canonical momentum variable $P_L\approx m(\tau) {\dot \Pi}_L$, we have for $\tau\geq \tau_0$
\begin{equation}
\label{eq:piLtau}
\Pi_L(\tau,\nu,P) = f_\nu(\tau) \Pi_L(\nu,P) + g_\nu(\tau) P_L(\nu,P), 
\end{equation}
with 
\begin{eqnarray}
f_\nu(\tau) &=& \left(\frac{\tau}{\tau_0}\right)^{\alpha_0}\Big[\cos\beta_\nu\eta-\frac{\alpha_0}{\beta_\nu}\sin\beta_\nu\eta\Big],\\
g_\nu(\tau) &=& \frac{\tau_0}{m_0}\Big(\frac{\tau}{\tau_0}\Big)^{\alpha_0}\frac{\sin\beta_\nu\eta}{\beta_\nu},
\end{eqnarray}
where $m_0=m(\tau_0)=(1+c_s^2){\bar\rho}_0\tau_0^5$.   Note  $f_\nu(\tau),g_\nu(\tau)$ are analytic functions of $\beta_\nu^2$, and therefore analytic for all $\nu\in\mathbb{C}$, and real for all $\nu\geq 0$.   For $c_s^2\geq 1/9$, the modes are purely oscillatory in $\eta\in\mathbb{R}$, times a power-law envelope $\sim \tau^{\alpha_0}$.  For $c_s^2< 1/9$ the same behavior (with a decaying power-law envelope) occurs if $\nu^2>
\nu_c^2 = \alpha_0^2/c_s^2 -1$, while for $\nu<\nu_c$, the modes are overdamped and decay monotonically as $\tau^{\alpha_0\pm|\beta_\nu|}$.  In the conformal case, $c_s^2=1/3$, the modes are purely oscillatory in $\eta$ with frequency $\epsilon_\nu$.

In the $T$ sector, we have
\begin{equation}
\label{eq:piTtau}
\Pi^A_T(\tau,\nu,P) = \Pi^A_T(\nu,P) + \left[\int^\tau_{\tau_0} {d\tau'\over m(\tau')}\right] P^A_T(\nu,P).
\end{equation}   
For constant $c_s^2$, the $\tau$ dependence of the vortex mode is $\sim \tau^{2\alpha_0}$ for $c_s^2\neq 1/3$ and $\sim\ln\tau$ in the conformal case $c_s^2=1/3$.  Thus, for $c_s^2\geq 1/3$ vortices grow in time, as they do in the case of fluctuations about a static fluid background.   In terms of the conformal time $\eta$, the background metric in the static frame becomes $ds^2 = \tau^2\left(-d\eta^2+d\ell^2_{\Hthree}\right)$, which is conformal to the static spacetime $\mathbb{R}\times \Hthree$.   Since the fluid action is conformally (Weyl) invariant for $c_s^2=1/3$, the logarithmic growth of the modes in the Milne comoving coordinates is seen to be equivalent to the usual linear in time growth of transverse perturbations about a static fluid background.  We discuss the conformal fluid $c_s^2=1/3$ in more detail below, in sec.~\ref{sec:conformal}.

Given the equal time two-point functions at $\tau_0$, as well as the solutions in Eqs.~(\ref{eq:piLtau}),(\ref{eq:piTtau}), it is now straightforward to calculate the two-point Wightman functions to quadratic order in the fluctuations.   In embedding space language, we find
\begin{equation}
\langle \Pi^M(\tau,X) \Pi^N(\tau',Y)\rangle = \int_0^\infty {d\nu\over 2\pi}\left[{\psi_{\nu_L}(\tau)\psi_{\nu_L}^*(\tau')}\Omega^{MN}_{\nu_L}(X,Y)+\psi_{\nu_T}(\tau)\psi_{\nu_T}^*(\tau')\Omega^{MN}_{\nu_T}(X,Y)\right],
\end{equation}
where the mode functions are
\begin{eqnarray}
\label{eq:psiL}
\psi_{\nu_L}(\tau) &=& {f_\nu(\tau)-2i\kappa_L(\nu) g_\nu(\tau)\over \sqrt{8\kappa_L(\nu)}},\\
\psi_{\nu_T}(\tau) &=&{1-2i\kappa_T(\nu)\int^\tau_{\tau_0} {d\tau'\over m(\tau')}\over\sqrt{8\kappa_T(\nu)}}.
\end{eqnarray}
These results form the basis for the computation of detector observables below.

 \section{Detector Observables}
 \label{sec:detectors}
 
 In the case of a static fluid background, the paradigmatic experimental observable is the response of the system to perturbations sourced by a weak external field.  The external field turns on at some initial time $t=0$ and couples to the fluid through some local operator(s) ${\cal O}(x)$, whose two-point retarded correlator governs the relaxation of the system back to the static state, and whose spectral function determines the spectrum of hydrodynamic modes.     
 
 In the quantum state $|\psi_0\rangle$ specified in the previous section, the expectation values of quantities such as $T^{\mu\nu}(x)$ or the particle number current $J^\mu(x)$ are in general non-zero, signifying a flux of conserved quantities carried out to infinity by the fluid's expansion, already at the level of one-point functions.   In this case, the natural observables are therefore the correlations between fluctuations of such macroscopically conserved charges measured by inertial detectors (relative to the Minkowski vacuum) placed at long distances from the origin, where the fluid's outward expansion is centered.   Here we will focus on two-point correlators of energy flux and of angular momentum as prototypical detector observables associated with the expanding quantum fluid.
 
Unlike the detectors usually employed in applications to collider physics~\cite{Hofman:2008ar}, the observables we introduce here do not live at the conformal null boundary of Minkowski spacetime.    Instead, we consider static observers at a fixed spatial distance $|{\vec x}|\equiv R\rightarrow \infty$ from the center of the Milne expansion.   Detectors placed along the worldlines of these static observers record nothing until they cross the future lightcone of the point $x^\mu=0$.  Once they pass through, they sit at the conformal boundary of each fixed-$\tau$ hypersurface, observing a flux of particles with velocities diminishing as $v=R/t\leq 1$ and diluting as $\sim t/(t^2-R^2)^{2}$ as they evolve in Minkowski time $t\geq R$.

\begin{figure}[t]
\centering
\includegraphics[width=0.75\textwidth]{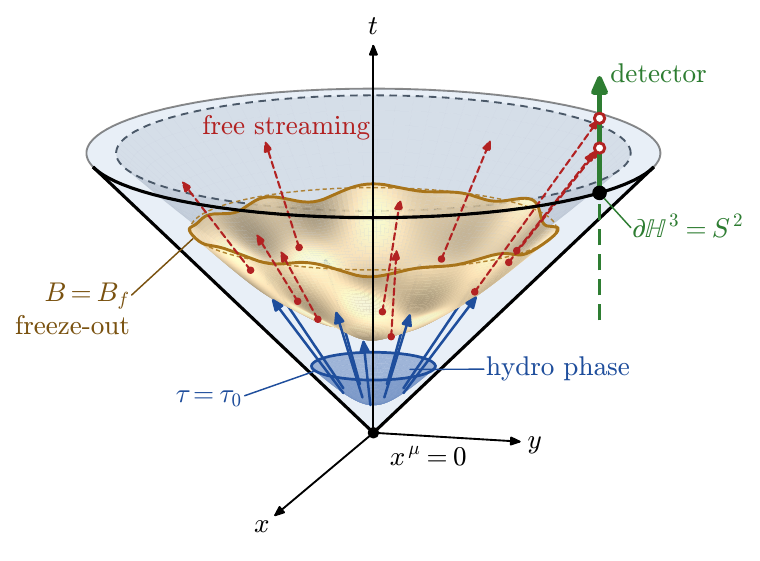}
\caption{Spacetime picture of the setup, with one spatial dimension suppressed.  The fluid fills the forward lightcone of $x^\mu=0$.  The state is specified on the hyperboloid $\tau=\tau_0$ and evolves hydrodynamically along the Milne flow until freeze-out, which in the EFT of sec.~\ref{sec:seft}, occurs on a spacelike hypersurface  $B=B_f$ that coincides with $\tau=\tau_f$ on the background but is displaced by the fluctuations.   Free-streaming particles then travel to a static detector at $|{\vec x}|=R\rightarrow\infty$, whose worldline enters the lightcone at a point on the conformal boundary $\partial\Hthree=S^2$ of the constant-$\tau$ hypersurfaces.}
\label{fig:spacetime}
\end{figure}

We will find that in order to define detector observables that are independent of $R\rightarrow\infty$, we need to assume that there is some sort of ``quench'' at some stage in the evolution of the medium, such that it makes a transition from a hydrodynamic phase governed by an equation of state $p=c_s^2\rho$ with constant $c_s^2$ to a free-streaming one with $p=0$, corresponding to free particles flying out to the detectors placed at $R\rightarrow\infty$.   This is analogous to (and partly motivated by) certain models of relativistic heavy ion collisions, where it is assumed that the state of  the system after the collision is described by quark-gluon hydrodynamics up to a certain time scale where hadronization into weakly-coupled color singlet particles, which subsequently propagate relativistically out to far away detectors, takes place.  However, unlike the case of heavy ion collisions, in our setup, the free-streaming particles are not ultra-relativistic, and our detectors are not placed at future null infinity.

In the scenario that we consider, the transition from a hydrodynamic phase to the free-streaming one occurs dynamically.  In this section we will not commit to a specific model of the transition, but rather assume that $F(B)$ in Eq.~(\ref{eq:s}) is such that as the background flow ${\bar B}(\tau)$ decreases monotonically from ${\bar B}(\tau_0)$, the equation of state interpolates from  $F(B)\propto B^{1+c_s^2\over 2}$ with constant $c_s$ at early times to $F(B)\propto B^{1/2}$ with $p=0$ at late times, corresponding to free particles arriving at detectors placed far away from the origin of the flow.    Note that for conformal fluids, $c_s^2=1/3$, it is possible to define detector observables independent of $R\rightarrow\infty$ without the need to assume a phase transition to dust at intermediate times in the evolution of the expanding medium.   In this section we consider $c_s^2\neq1/3$ and devote sec.~\ref{sec:conformal} to the special case of conformal fluids.

Before committing to a model of the phase transition, we first express the detector observables of interest in terms of the embedding space hydrodynamic field $\Pi^M(\tau,X)$ defined above in sec.~\ref{sec:quant}.   We consider a static observer at fixed ${\vec x}$ whose worldline is tangent to the vector $u^\mu_{\cal O}=(1,0,0,0)$ in the Minkowski coordinates, and take the limit $R=|{\vec x}|\rightarrow\infty$.   We will parameterize the evolution of this observer using the rapidity $\zeta$ of the outgoing fluid element seen at a given Minkowski time $t$, $\tanh\zeta=R/t$.  The observer carries a detector that measures the energy-momentum flux $F^\mu_{\cal O}= - [T^\mu{}_\nu u^\nu_{\cal O}]_{\perp}$ (with $\perp$ denoting the projection orthogonal to the observer's four-velocity).    Introducing a null four-vector $P^A=(1,{\vec n}={\vec x}/R)$, i.e. a point on the conformal boundary of any constant-$\tau$ hypersurface, the energy flux measured by the detector is then 
 \begin{equation}
F_{\cal O} = F^\mu_{\cal O} P_\mu = -(u_{\cal O}\cdot u) (\rho+p) \left(u\cdot P+(u_{\cal O}\cdot u)(u_{\cal O}\cdot P)\right),
 \end{equation}
 and the kinematic distribution of energy deposited into a detector cell that spans a solid angle $d\Omega$ about the origin is
 \begin{equation}
{d E(X)\over d\zeta d\Omega} =\lim_{R\rightarrow \infty} {R^3\over \sinh^2\zeta} F_{\cal O}.
 \end{equation}
 The detector measures a background flux ${\bar F}_{\cal O}=\langle\psi_0|F_{\cal O}|\psi_0\rangle= {1\over 2}( {\bar\rho} +{\bar p}) \sinh 2\zeta$ due to the outward expansion, while to linear order in the quantum fluctuations, we have $F_{\cal O}={\bar F}_{\cal O}+\delta F_{\cal O}$ with
 \begin{equation}
\delta F_{\cal O}= {\bar F}_{\cal O}\left[(1+c_s^2)\nabla\cdot {\Pi} +  {2\coth 2\zeta\over \sinh\zeta}\tau u_{\cal O}\cdot {\dot\Pi}\right],
 \end{equation}
 during either the hydrodynamic phase with $p=c_s^2\rho$ or the late-time free streaming one with $c_s=0$ (here $u^M_{\cal O}$ is the embedding space ($=$ Minkowski) four-velocity of the static detector).  In obtaining this result, we have used the fact that to linear order in fluctuations, $\delta\rho =\rho-{\bar\rho} = ({\bar \rho}+{\bar p})\nabla \cdot \Pi$, and that the fluid four-velocity in the Milne frame is $u^\mu\approx{\bar u}^\mu + \delta u^\mu =(1,-\partial_\tau \pi^I)$.
 
 In the free-streaming phase both the $L$ and $T$ components satisfy $\partial_\tau(\tau^2{\dot\Pi}^M)=0$, so that the combinations
\begin{equation}
\label{eq:piinf}
\Pi^M_\infty(X)\equiv \Pi^M(\tau,X)+\tau{\dot\Pi}^M(\tau,X),\qquad
P^M_\infty(X)\equiv m(\tau){\dot\Pi}^M(\tau,X)
\end{equation}
are independent of $\tau$, with $\Pi^M_\infty=\lim_{\tau\rightarrow\infty}\Pi^M$.  It follows that during freeze-out, detectors at $R\rightarrow\infty$ only measure the energy fluctuations carried out by phonons 
 \begin{equation}
{d E(X)\over d\zeta d\Omega} =\overline{{d E\over d\zeta d\Omega}}\left[1+\nabla\cdot \Pi_\infty(X)\right],
 \end{equation}
with $\overline{{dE/d\zeta\,d\Omega}}={\bar\rho}(\tau)\tau^3\cosh\zeta\sinh^2\!\zeta$ finite (independent of $\tau$) as $R\rightarrow\infty$.  (In this equation, the bulk point $X$ is related to the coordinates of the detector $(\zeta,{\vec n})$ by $X^M=(\cosh\zeta,\sinh\zeta {\vec n})$).   The normalized energy distribution
\begin{equation}
{\cal E}({\vec n},\zeta) \equiv {{d E(X)/d\zeta d\Omega}\over \overline {d E/d\zeta d\Omega}}
\end{equation}
 has a connected two-point function that directly measures phonon correlations that reach detectors at infinity
 \begin{equation}
 \langle {\cal E}({\vec n},\zeta) {\cal E}({\vec n'},\zeta')\rangle_c=\langle\psi_0|\nabla\cdot {\Pi}_\infty(X) \nabla\cdot \Pi_\infty(X')|\psi_0\rangle.
 \end{equation}

 An almost identical story holds for two-point correlators of the remaining components of the four-momentum flux $F^\mu{}_{\cal O}$ as well as the flux $[J^\mu]_\perp  P_\mu$ of the particle current $J^\mu= \sqrt{B} u^\mu$:   during the freeze-out phase, detectors that measure these quantities are to linear order proportional to $\nabla\cdot \Pi_\infty(X)$ up to kinematic factors, and are therefore only sensitive to the $L$-sector.   For example, the number of particles seen by the detector at $R\rightarrow\infty$ is
 \begin{equation}
{dN(X)\over d\zeta d\Omega} = \overline{dN\over d\zeta d\Omega} \left[1+\nabla\cdot{\Pi}_\infty(X)\right],
 \end{equation}
 with $\overline{dN/ d\zeta d\Omega}= \sqrt{\bar B}\tau^3 \sinh^2\zeta$,  $\tau$-independent, so that the connected two-point correlator of ${dN(X)/ d\zeta d\Omega}$ is again proportional to the Wightman function with two insertions of $\nabla\cdot{\Pi}_\infty(X)$. 
 
   On the other hand, we find that the $T$-modes do leave an imprint on detectors at infinity that measure the angular momentum of the hydrodynamic fluctuations.   Starting from the Minkowski coordinate expression for the fluid's angular momentum current,
 \begin{equation}
 J^{\alpha\beta,\mu}=x^\alpha T^{\mu\beta}- x^\beta T^{\mu\alpha}
 \end{equation}
 we define the angular momentum flux  $J^{\alpha\beta}_{\cal O}$ seen by the observer as the orthogonal projection of  $J^{\alpha\beta,\mu}$ (on the index $\mu$) dotted into the position $P^A=(1,{\vec n})\in\partial\Hthree$ of the detector on the conformal boundary.   During the free-streaming phase where the pressure vanishes, detectors measure an angular momentum flux $J^{\alpha\beta}_{\cal O}=\rho \left(u\cdot P+(u\cdot u_{\cal O}) (P\cdot u_{\cal O})\right)\left(x^\alpha u^\beta-x^\beta u^\alpha\right)$, which has a vanishing one-point function ${\bar J}^{\alpha\beta}_{\cal O}=\langle\psi_0|J^{\alpha\beta}_{\cal O}|\psi_0\rangle=0$ on the Milne flow ${\bar u}^\mu=x^\mu/\tau$.   It is more convenient to express the quantum fluctuations in $J^{\alpha\beta}_{\cal O}$ in terms of an angular momentum flux vector which is purely spatial in the static detector's frame, and tangent to the sphere $|{\vec x}|=R.$ 
  \begin{equation}
J^\mu_{\cal O}\equiv-{1\over 2}\epsilon^\mu{}_{\nu\alpha\beta} u^\nu_{\cal O} J^{\alpha\beta}_{\cal O}.
 \end{equation}
 The detector observable associated with this quantity is the distribution
 \begin{equation}
{\vec {\cal J}}(\zeta,{\vec n})\equiv {d{\vec J}(X)\over d\zeta d\Omega}= \lim_{R\rightarrow\infty} {R^3\over\sinh^2\zeta} {\vec J}_{\cal O}.
 \end{equation}

 To linear order in the velocity fluctuation, ${ J}^\mu_{\cal O}\approx  -{\bar\rho}\sinh\zeta\epsilon^\mu{}_{\nu\alpha\beta} u^\nu_{\cal O}x^\alpha\delta u^\beta$ is also purely spatial in the Milne frame, with components ${\vec J}^I_{\cal O}$ that are collinear with ${\vec J}^i_{\cal O}$ in the frame of the detector, ${\vec J}^i_{\cal O}\approx\tau {\vec J}^I_{\cal O}\approx -{\tau^2} {\bar\rho}\sinh{\zeta}\cosh\zeta ({\vec X}\times \dot{\vec\pi})^I$ (we define the cross product of vectors on $\Hthree$ as $({\vec A}\times {\vec B})_I =\sqrt{h}\epsilon_{IJK} A^J B^K$).  During the freeze out phase, the detector then measures the operator
 \begin{equation}
 \label{eq:jay}
 {\cal J}^i(\zeta,{\vec n})=-\sinh^2\zeta\cosh\zeta ({\vec X}\times {{\vec P}}_\infty(X))^I,
 \end{equation}
which receives unsuppressed contributions from the $T$ modes as well as the $L$ modes.   
 
\begin{figure}[t]
\centering
\includegraphics[width=0.55\textwidth]{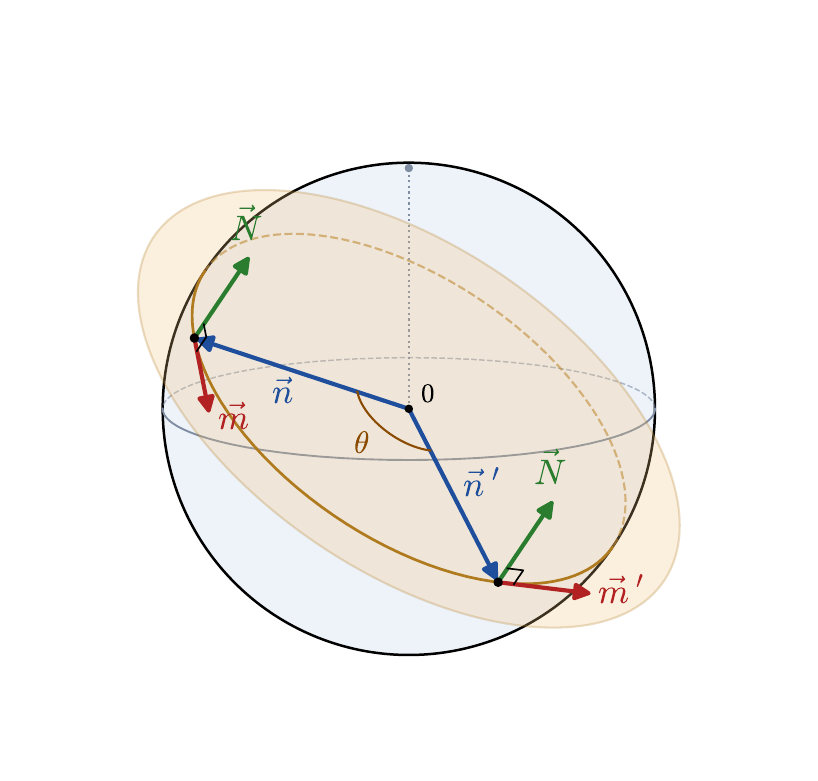}
\caption{Geometry of the helicity basis.  The unit vectors ${\vec n},{\vec n'}$ are the angular positions of the two detectors, separated by an angle $\theta$.   ${\vec N}$ is the unit normal to the plane spanned by ${\vec n},{\vec n'}$, and ${\vec m},{\vec m'}$ are tangent to the great circle through ${\vec n},{\vec n'}$, so that $({\vec m},{\vec N})$ and $({\vec m'},{\vec N})$ are orthonormal bases for the tangent spaces to $S^2$ at the two detectors.}
\label{fig:basis}
\end{figure}

 To organize the components of the correlator $\langle {\cal J}^i(\zeta,{\vec n}) {\cal J}^j(\zeta',{\vec n}')\rangle$ we construct a helicity basis ${\vec \epsilon}_{\pm}(X)$ of  vectors orthogonal to the angular position ${\vec n}$ in the detector frame as follows.   Let ${\vec N} = {\vec n}\times {\vec n'}/|{\vec n}\times {\vec n'}|$ be the unit vector orthogonal to the plane spanned by ${\vec n},{\vec n'}$.    The tangent vectors to the geodesic connecting the points ${\vec n},{\vec n'}\in S^2$ are then  ${\vec m}={\vec N}\times {\vec n},$  ${\vec m'}={\vec N}\times {\vec n'},$ respectively (oriented from ${\vec n}$ to ${\vec n'}$ at both points, see fig.~\ref{fig:basis}).    Then the helicity eigenvectors at the detector located at $X$ are 
 \begin{equation}
{\vec\epsilon}_\pm(X)= {{\vec m}\pm i {\vec N}\over\sqrt{2}}, 
 \end{equation}
 with ${\vec \epsilon}_h(X)\cdot {\vec \epsilon}^*_{h'}(X) =\delta_{hh'}$  and ${\vec \epsilon}_h(X) \cdot {\vec \epsilon}_h(X)=0$  for $h,h'=\pm$. The projection of ${\cal {\vec J}}(X)$ onto this basis is ${\cal {J}}_{h}(X) = {\vec\epsilon}^{\,*}_{h}(X)\cdot {\cal {\vec J}}(X)$.  In embedding space language, ${\vec N},{\vec m},{\vec m}'$ lift to 
\begin{eqnarray}
\label{eq:upliftN}
{\vec N}&\rightarrow& N^M = - {\epsilon^M{}_{PQR} u_{\cal O}^P X^Q X'^R\over \sinh\zeta\sinh\zeta'\sin\theta},\\
{\vec m}&\rightarrow&m_X^M=- {\epsilon^M{}_{PQR} u_{\cal O}^P N^Q X^R\over\sinh\zeta},\\
\label{eq:upliftmp}
{\vec m'}&\rightarrow&m_{X'}^M=- {\epsilon^M{}_{PQR} u_{\cal O}^P N^Q X'^R\over \sinh\zeta'},
\end{eqnarray}
while 
$({\vec X}\times {{\vec P}}_\infty(X))^I$ lifts to $-\epsilon^M{}_{NPQ} u_{\cal O}^N X^P {P}_\infty^Q(X)/\cosh\zeta$.   Armed with Eqs.~(\ref{eq:upliftN})-(\ref{eq:upliftmp}), together with the decomposition of the Wightman function $\langle P^M P^N\rangle$ into invariant tensors,
\begin{equation}
\label{eq:ff}
\langle {P}^M_\infty(X) {P}^N_\infty(X')\rangle = {w_1(s)} [h_X\cdot h_{X'}]^{MN} + {w_2(s)} {X'}^M_X X^N_{X'},
\end{equation}
the helicity-basis $\langle{\cal J}_h{\cal J}_{h'}\rangle$ has the form
\begin{eqnarray}
\nonumber
\langle{\cal {J}}_{h}(X) {\cal {J}}_{h'}(X')\rangle={1\over 2}\sinh^3\zeta\sinh^3\zeta' \left[w_1(s)(1-h\,h' \cos\theta) + h\,h' w_2(s)\,\sinh\zeta\sinh\zeta'\sin^2\!\theta\right]\\
\label{eq:jj}
\end{eqnarray}
where we recall that the geodesic distance $s$ between the detectors is given by $\cosh s=-X\cdot X'=\cosh\zeta\cosh\zeta'-\sinh\zeta\sinh\zeta' \cos\theta$.  It is also straightforward to obtain expressions for the mixed $\langle {\cal E}{\cal J}\rangle$, $\langle {\cal J}{\cal E}\rangle$ correlators.  By $O(3,1)$ invariance, 
 \begin{eqnarray}
\langle {P}_\infty^M(X)\, \nabla\cdot \Pi_\infty(X')\rangle &=& w_\times(s)\, {X'}^M_X,
\end{eqnarray}
so that, in the helicity basis, the detector two-point function is proportional to ${\vec N}\cdot {\vec\epsilon}_h$ times the scalar function $w_\times(s)$,
\begin{eqnarray}
\langle {\cal J}_h(\zeta,{\vec n})\, {\cal E}({\vec n'},\zeta')\rangle &=& +{i h\over\sqrt{2}} \sinh^3\zeta\,\sinh\zeta'\,\sin\theta\; w_\times(s),
\end{eqnarray}  
and similarly for $\langle {\cal E}{\cal J}\rangle$.

  \subsection{Effective field theory of sudden phase transitions}
 \label{sec:seft}
 To obtain explicit expressions for the detector observables $\langle{\cal E} {\cal E}\rangle_c$, $\langle{\cal J} {\cal J}\rangle$, $\langle{\cal J} {\cal E}\rangle$ measured during the free-streaming phase in terms of the initial state $|\psi_0\rangle$ of the quantum fluid, we need to specify a model of the quench dynamics.   In general, given an equation of state $F(B)$ that interpolates between $F(B)\propto B^{1+c_s^2\over 2}$ at early times and $F(B)\propto B^{1/2}$ as $\tau\rightarrow\infty$, one can in principle integrate (numerically) the equation of motion for ${\vec\pi}$ to obtain the mode functions $\psi_{\nu_{L,T}}(\tau\rightarrow\infty)\equiv \psi_{\nu_{L,T}}(\infty)$ in terms of the initial data at $\tau=\tau_0$.  This can be formally expressed in terms of an $S$-matrix (canonical transformation) ${\cal S}\in\mbox{SL}(2,{\mathbb R})$ that generates time evolution on the canonical pair $\Psi_{\nu_{L,T}}(\tau)=(\psi_{\nu_{L,T}}(\tau), m(\tau){\dot \psi_{\nu_{L,T}}(\tau)})$,
 \begin{equation}
\Psi_{\nu_{L,T}}(\infty) = {\cal S}_{L,T}(\nu) \cdot \Psi_{\nu_{L,T}}(\tau_0) =
\left(\begin{array}{cc} 
\mathsf{A} & \mathsf{B} \\
\mathsf{C} & \mathsf{D}
\end{array}
\right)
\cdot 
 \left(\begin{array}{c}
{1\over\sqrt{8\kappa_{L,T}(\nu)}}\\
-i\sqrt{\kappa_{L,T}(\nu)\over 2}
\end{array}\right).
 \end{equation}
 Note that in the $T$-sector, conservation of vorticity  implies $m(\tau){\dot \psi}_{\nu_T}(\tau) =-i\sqrt{\kappa_{T}(\nu)\over 2},$ for all times, independent of how one models the phase transition.
 
In terms of $S$-matrix elements, the connected energy correlator $C(s)=\langle {\cal E}(X) {\cal E}(X')\rangle_c$ is 
 \begin{eqnarray}
C(s)=\int_0^\infty\frac{d\nu}{2\pi}\;(1+\nu^2)\,S_L(\nu)\;\Omega_\nu(s)=\int_0^\infty\frac{d\nu}{\pi^2}\,\frac{\nu\sin\nu s}{\sinh s}\,(1+\nu^2)\left[{\mathsf{A}^2(\nu)\over 8\kappa_L(\nu)} +{1\over 2}{\kappa_L(\nu)}\mathsf{B}^2(\nu) \right],
 \end{eqnarray}
 and in the $\langle {\cal J}{\cal J}'\rangle$ channel
 \begin{equation}
\langle {P}^M_\infty(X) {P}^N_\infty(X')\rangle=\int_0^\infty{d\nu\over 2\pi} \left[S^P_L(\nu)\Omega^{MN}_{\nu_L}+S_T(\nu)\Omega^{MN}_{\nu_T}\right],
 \end{equation}
 or in terms of the tensor decomposition of Eq.~(\ref{eq:ff}),
 \begin{align}
w_1(s)&=\int_0^\infty\frac{d\nu}{2\pi}\Big[\frac{S_T(\nu)}{\nu^2}\Big((1+\nu^2)\Omega_\nu+z\,\Omega'_\nu\Big)-\frac{S^P_L(\nu)}{1+\nu^2}\,\Omega'_\nu\Big],\label{eq:c1}\\
w_2(s)&=\int_0^\infty\frac{d\nu}{2\pi}\Big[-\frac{S_T(\nu)}{\nu^2}\Big(2\Omega'_\nu+z\,\Omega''_\nu\Big)+\frac{S^P_L(\nu)}{1+\nu^2}\,\Omega''_\nu\Big],\label{eq:c2}
\end{align}
 with the spectral functions
 \begin{eqnarray}
 S_L(\nu) &=& {\mathsf{A}^2(\nu)\over 8\kappa_L(\nu)} + {1\over 2}\kappa_L(\nu)  \mathsf{B}^2(\nu), \\
 S^P_L(\nu) &=& {\mathsf{C}^2(\nu)\over 8\kappa_L(\nu)} + {1\over 2}\kappa_L(\nu)  \mathsf{D}^2(\nu), \\
 S_T(\nu) &=& {1\over 2}\kappa_T(\nu).
 \end{eqnarray}
 
Rather than cook up a specific model $F(B)$ of the quench in which the phase transition happens gradually and smoothly and the $S$-matrix elements can be integrated numerically, we will employ a sudden approximation, in which the transition takes place over an interval $\Delta_f\ll 1$ in $\ln\tau$, i.e. over a time $\tau_f\Delta_f$ that is short compared to the duration of the hydrodynamic phase.  The advantage of this sudden approximation is that, at least in certain kinematic limits, the effects of the quench can be treated analytically and systematically, by constructing an EFT whose Wilson coefficients scale like powers of $\Delta_f\rightarrow 0$.   

To zeroth order in the power counting, the EFT is simply Eq.~(\ref{eq:s}) with a function $F(B)$ of the form 
 \begin{equation}
\label{eq:freezeoutf}
F(B) = -\theta(B-B_f)\rho(B_f) \left({B\over B_f}\right)^{1+c_s^2\over 2} - \theta(B_f-B)\rho(B_f)\left({B\over B_f}\right)^{1\over 2}.
\end{equation}
Thus, to leading order in the small $\Delta_f$ expansion, the dynamics is such that the fluid with equation of state $p=c_s^2\rho$ expands and dilutes until it reaches a comoving density $n_f=\sqrt{B_f}$, at which point it switches over to free-streaming with $c_s^2=0$.  Because $F(B)$ is continuous across the transition, the quench is such that the energy density $\rho$ does not change when the fluid expands to $B=B_f$.  However, $F'(B)$ has a step function discontinuity at $B=B_f$, and therefore the fluid's pressure changes abruptly during the quench.  Moreover the effective speed of sound has a delta function discontinuity, since
 \begin{equation}
 \label{eq:cssing}
\frac{dp}{d\ln n}\Big|_{\bar n(\tau)}=(\bar\rho+\bar p)\cs^2\,\theta(\tau_f-\tau)+\frac{\cs^2{\bar \rho}(\tau_f)\tau_f}{3}\,\delta(\tau-\tau_f),
\end{equation}
and therefore, strictly speaking, the $\Delta_f\rightarrow 0$ limit is apparently acausal, with sound speed growing without bound during the transition to the free-streaming phase.   As usual, this acausal behavior is not a pathology of the underlying theory, simply an indication that the EFT has a limited kinematic regime of validity, and its predictions are trustworthy only in this regime.

The $\Delta_f\rightarrow 0$ limit, in which the transition happens sharply on a spacelike hypersurface where $B$ is constant, is similar in spirit to the Cooper-Frye formalism~\cite{Cooper:1974mv} in relativistic heavy ion physics, where a hydrodynamic phase is matched to the Boltzmann distribution of free-streaming particles on a freeze-out hypersurface in order to read out spectral distributions.   For the equation of state in Eq.~(\ref{eq:freezeoutf}), the condition $B(x,\phi^I(x))=B_f$ determines a freeze-out hypersurface $\Sigma_f$, depicted in fig.~\ref{fig:spacetime}, which to linear order in the fluctuations is given by $\tau({\vec X})=\tau_f +\delta\tau({\vec X})$ in the background Milne coordinates, where $\tau_f$ is the time such that the background flow undergoes the quench, ${\bar B}(\tau_f)=B_f$, and the time offset $\delta\tau({\vec X})$ is determined by the particle density fluctuation $\delta n\propto \nabla\cdot {\vec \pi}$,
\begin{equation}
{\delta\tau({\vec X})\over \tau_f}=+{1\over 3}\nabla\cdot{\vec \pi}(\tau_f,{\vec X}).
\end{equation}

Beyond the leading order, the EFT that describes deviations from the sudden approximation is the fluid Lagrangian, coupled to a spacelike brane (or defect) localized at $B=B_f$.    The total action is $S+S_{\Sigma_f}$, with bulk action as in Eq.~(\ref{eq:s}) with the $F(B)$ of Eq.~(\ref{eq:freezeoutf}), and a defect localized piece of the form
\begin{equation}
\label{eq:sbrane}
S_{\Sigma_f} =\int d^3{\sigma}\sqrt{\gamma} {\cal L}_{\Sigma_f},
\end{equation}
where $\sigma^I$ are intrinsic coordinates on the hypersurface $\Sigma_f$ of constant $B$, $\gamma$ is the determinant of its induced metric, and ${\cal L}_{\Sigma_f}$ contains an infinite tower of local SDiff and spacetime diffeomorphism invariant operators constructed out of $\phi^I(x)$, $g_{\mu\nu}(x)$ and the volume form $\Omega_{IJK}$ introduced in sec.~\ref{sec:fluideft}.   
The Wilson coefficients of the operators in Eq.~(\ref{eq:sbrane}) scale like $\rho(B_f)$ times positive powers of $\tau_f\Delta_f$, and by matching are related to the moments of the smooth equation of state $F(B)$, if it is known.
However, it is also possible to use the EFT parameterization without specifying the function $F(B)$ a priori, in order to predict the most general form of the detector correlators at any given order in the small parameter $\Delta_f \ll 1$.

\subsubsection{Results in the sudden approximation}

 To leading order in powers of $\Delta_f$, we may ignore the defect Lagrangian, so that  at the level of the quadratic Lagrangian Eq.~(\ref{eq:Spi2}) for ${\vec\pi}$, the effect of the local quench is determined by the delta function singularity in the coefficient of $(\nabla\cdot{\vec \pi})^2$, Eq.~(\ref{eq:cssing}), which adds to the equations of motion Eq.~(\ref{eq:pieom}) a corresponding delta function at $\tau=\tau_f$.  Integrating the modified Eq.~(\ref{eq:pieom}) over a small window around $\tau=\tau_f$ then gives the matching condition for the time derivative across this surface
\begin{equation}
\left. ({\bar\rho}(\tau)+{\bar p}(\tau))\partial_\tau{\vec\pi}(\tau,{\vec X})\right|^{\tau^+_f}_{\tau^-_f} =\frac{\cs^2{\bar \rho}(\tau_f)}{3\tau_f}\nabla(\nabla\cdot{\vec\pi}(\tau_f,{\vec X})),
\end{equation}
while ${\vec\pi}$ is itself continuous.  On the $T$-modes, the matching condition implies continuity of the canonical momentum variable,  ${\dot \Pi}^A_T(\tau^+_f,\nu,P)=(1+c_s^2){\dot \Pi}^A_T(\tau^-_f,\nu,P)$, while on the $L$ modes,
\begin{equation}
\label{eq:piLmatch}
{\dot \Pi}_L(\tau^+_f,\nu,P)-(1+c_s^2) {\dot \Pi}_L(\tau^-_f,\nu,P)=-\frac{\cs^2}{3\tau_f}(1+\nu^2) \Pi_L(\tau_f,\nu,P).
\end{equation}
Consequently, to leading order in $\Delta_f\rightarrow 0$, the $S$-matrix that relates the modes at $\tau_0$ and $\tau\rightarrow\infty$ is
\begin{equation}
\left.{\cal S}_{L}(\nu)\right|_{{\cal O}(\Delta_f^0)} = 
\left(\begin{array}{cc} 
1 & {1\over{\bar\rho}(\tau_f)\tau_f^4}\\
0  & 1 \\
\end{array}
\right)
\cdot 
\left(\begin{array}{cr} 
1 & 0 \\
 - {c_s^2\over 3} {\bar\rho}(\tau_f)\tau_f^4 (1+\nu^2) & 1\\
\end{array}
\right)\cdot
\left(\begin{array}{cc} 
f_\nu(\tau_f) & g_\nu(\tau_f) \\
m(\tau_f^-) {\dot f}_\nu(\tau_f) & m(\tau_f^-) {\dot g}_\nu(\tau_f) \\
\end{array}
\right).
\end{equation}
Notice that the discontinuity in the time derivative of $\Pi_L$ grows towards the UV, i.e. at large $\nu$, reflecting the sudden nature of the phase transition.  In a more realistic model of the quench dynamics, the background fluid would freeze out more gradually, over the finite time scale $\tau_f\Delta_f$, and the UV growth of the discontinuity would be softened at sufficiently large $\nu$ such that $\epsilon_\nu=c_s\sqrt{1+\nu^2}\gtrsim 1/\Delta_f$.   As in any EFT, the UV divergences are an artifact of the $\Delta_f\rightarrow 0$ limit, whose effect can be absorbed into renormalization of the Wilson coefficients in Eq.~(\ref{eq:sbrane}).

In general, the EFT can be used to study the behavior of correlators such as $C(s)$ for arrangements of detectors such that $s$ is not sensitive to the large $\nu$ behavior of the spectral functions $S_{L,T}(\nu)$ or $S^P_L(\nu)$.  Given the form of the $S$-matrix elements in the $\Delta_f\rightarrow 0$ limit, there are two features of the observable that are generic, but whose detailed properties lie outside the regime of validity of our EFT.   One is the coincident limit $s\rightarrow 0$, which is determined by the $\nu\rightarrow\infty$ behavior of the integrand, and is therefore beyond both the bulk hydrodynamic EFT and the sudden approximation.   For a generic kernel $\kappa_L(\nu)$, one expects the $s\rightarrow 0$ behavior of $C(s)$ to take the form of singular powers of $1/s$, whose exponents are not calculable (model dependent), as well as the usual contact terms involving $\delta(s)$ and its derivatives stemming from the coincident limit of composite operators.   

A second generic feature of the sudden approximation is the presence of ``sound cone'' singularities at the sound horizon $s=s_*\approx 2 c_s\eta_f=2 c_s \ln{\tau_f\over\tau_0}$ (determined by the characteristics of the second order PDE Eq.~(\ref{eq:pieom})) leading to sharp features in the shape of the detector correlators as a function of $s\rightarrow s_*$.   Although the sharp behavior near the sound cone is a robust prediction of the EFT, the detailed behavior near it is again dominated by the $\nu\rightarrow\infty$ spectral functions, and therefore beyond the validity of either the bulk hydrodynamic or defect quench descriptions of the dynamics.

\begin{figure}[t]
\centering
\includegraphics[width=\textwidth]{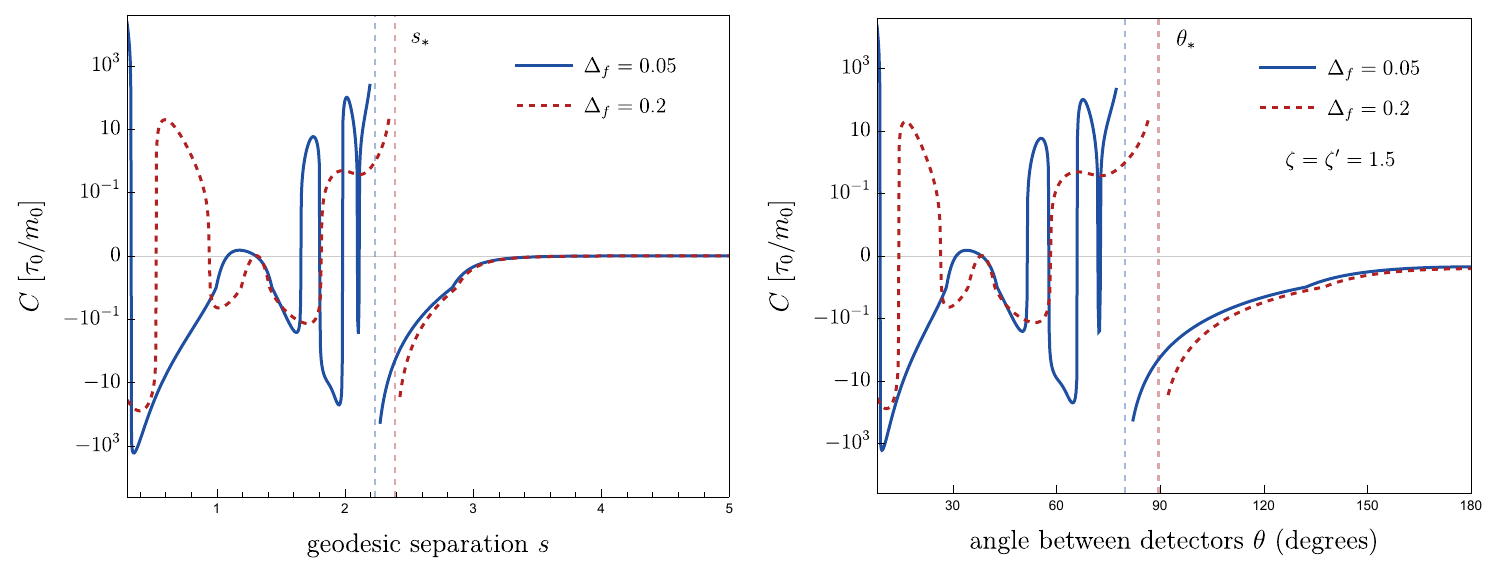}
\caption{The energy correlator $C$, in units of $\tau_0/m_0$, for $c_s^2=0.2$, $\tau_f/\tau_0=10$ and initial state kernel $\kappa_L(\nu)=(m_0/2\tau_0)\,c_s(1+\nu^2)^{1/2}$, in a model of the quench with smooth $F(B)= -\rho_f\, 2^{-{3\over 2}\Delta_f c_s^2}\left({B\over B_f}\right)^{1/2}\left[1+\left({B\over B_f}\right)^{1\over 3\Delta_f}\right]^{{3\over 2}\Delta_f c_s^2}$, for which the background makes the transition from $p=c_s^2\rho$ to $p=0$ over an interval $\Delta_f$ in $\ln\tau$ centered at $\tau=\tau_f$.   Left: $C$ as a function of the geodesic separation $s$.  Right: $C$ as a function of the angle $\theta$ between two detectors at equal rapidity $\zeta=\zeta'=1.5$.   Solid lines correspond to $\Delta_f=0.05$ and dashed lines to $\Delta_f=0.2$.  The vertical axis is linear for $|C|<10^{-2}$ and logarithmic otherwise.   The vertical lines mark the sound horizon $s_*=2\int d\eta\,(dp/d\rho)^{1/2}$ (respectively, the corresponding angle $\theta_*$), where the correlator remains singular for finite $\Delta_f$.  The integral over $\nu$ is defined with a smooth cutoff at $\nu\gg 1$, and the curves shown do not depend on it.   The curves are not shown for $s<0.3$ and for $|s-s_*|<0.04$, where the result is dominated by modes with $\nu\gg 1$ that lie outside the regime of validity of the hydrodynamic description.}
\label{fig:EEsmooth}
\end{figure}

On the other hand, the EFT description does yield a systematic description for values of $s$ either inside or outside the sound cone but away from $s\rightarrow 0$ or $s\rightarrow s_*$.   For $0<s<s_*$, the theory predicts the familiar acoustic oscillations of relativistic hydrodynamics in expanding~\cite{Kapusta:2012sd} (or cosmological) backgrounds, while for $s>s_*$ the detector correlators exhibit non-trivial tails that in general carry information about both the initial state and the evolution during the hydrodynamic phase up to freeze-out at $\tau=\tau_f$.  These features are illustrated in fig.~\ref{fig:EEsmooth}, for a model in which the transition to the free-streaming phase occurs smoothly over a finite width $\Delta_f$ in $\ln\tau$.

In particular, the $s\rightarrow\infty$ behavior has a simple analytical description for a broad class of initial state kernels.  For example if $(1+\nu^2) S_L(\nu)$ is analytic in the interior of the first quadrant of the complex-$\nu$ plane, with possible singularities on the positive imaginary axis\footnote{E.g., the kernel corresponding to the family of operators $(-\nabla_L^2)^p\rightarrow (3+\nu^2)^p,$ or $(-\nabla(\nabla\cdot))^p\rightarrow (1+\nu^2)^p$, the latter of which includes the phonon vacuum ($p=1/2$), is in this category.}, we can express the energy correlator as a Laplace transform 
\begin{equation}
C(s) = -{1\over\pi^2\sinh s}{\int_0^\infty} du\, u e^{-s u}\mbox{Im}\left.\left[(1+\nu^2)S_L(\nu)\right]\right|_{\nu=iu+0^+}
\end{equation}
for $s>s_*$.  Then the $s\rightarrow\infty$ behavior is dominated by the region of the integrand where $S_L(\nu)$ has a branch point or pole on the upper imaginary axis.   E.g., if the kernel has the behavior $\kappa_L(\nu)\approx \kappa_0 (\nu^2+\nu^2_0)^p$ near $\nu=i\nu_0\neq i$, then 
\begin{equation}
\label{eq:Casneq1}
C(s) ={1-\nu_0^2\over2\pi} e^{-s(1+\nu_0)}\left[ {\mathsf{A}^2(i\nu_0)\over 4\kappa_0\Gamma(p)} \left({2\nu_0\over s}\right)^{1-p}+{\kappa_0 \mathsf{B}^2(i\nu_0)\over \Gamma(-p)} \left({2\nu_0\over s}\right)^{1+p}\right].
\end{equation}
Here and below, if the coefficient of an asymptotic contribution vanishes due to a pole of the Gamma function in the denominator, the corresponding singularity may be removable, in which case the large-$s$ behavior is determined by the next singularity in the complex $\nu$-plane.  The asymptotic correlator carries information about both the initial state and the dynamics, encoded in the transfer coefficients $\mathsf{A}(\nu)$, $\mathsf{B}(\nu)$, 
\begin{eqnarray}
\mathsf{A}(\nu) &=&\left(\frac{\tau_f}{\tau_0}\right)^{\alpha_0}\!\!\left(\left(1-{1\over 3}\epsilon^2_\nu\right)\cos\beta_\nu\eta_f-\left\{\alpha_0(1-{1\over 3}\epsilon^2_\nu)+(1+\cs^2)\epsilon^2_\nu\right\}\frac{\sin\beta_\nu\eta_f}{\beta_\nu}\right),\\
\mathsf{B}(\nu) &=&{\tau_0\over m_0}\left(\frac{\tau_f}{\tau_0}\right)^{\alpha_0}\!\!\left((1+\cs^2)\cos\beta_\nu\eta_f+\left\{1-{1\over 3}\epsilon^2_\nu+\alpha_0(1+\cs^2)\right\}\frac{\sin\beta_\nu\eta_f}{\beta_\nu}\right),
\end{eqnarray}
with the initial density terms dominating for $p>0$ and the initial momentum for $p<0$.  If the branch point or pole is at $\nu=i$, the asymptotic observable for large $s$ becomes instead
 \begin{equation}
C(s) ={e^{-2s}\over2\pi} \left[ {1\over 4\kappa_0\Gamma(p-1)} \left({2\over s}\right)^{2-p}+{\kappa_0 \mathsf{B}^2(i)\over \Gamma(-p-1)} \left({2\over s}\right)^{2+p}\right].
\end{equation}
In this case, $C(s\rightarrow\infty)$ only carries information about the hydrodynamic phase if $p<0$, when the second term, with $\mathsf{B}(i) ={\tau_0\over m_0} \left[\left(1+\cs^2+{1\over 2\alpha_0}\right)\left({\tau_f/\tau_0}\right)^{2\alpha_0}-{1\over 2\alpha_0}\right]$, dominates.

\begin{figure}[t]
\centering
\includegraphics[width=\textwidth]{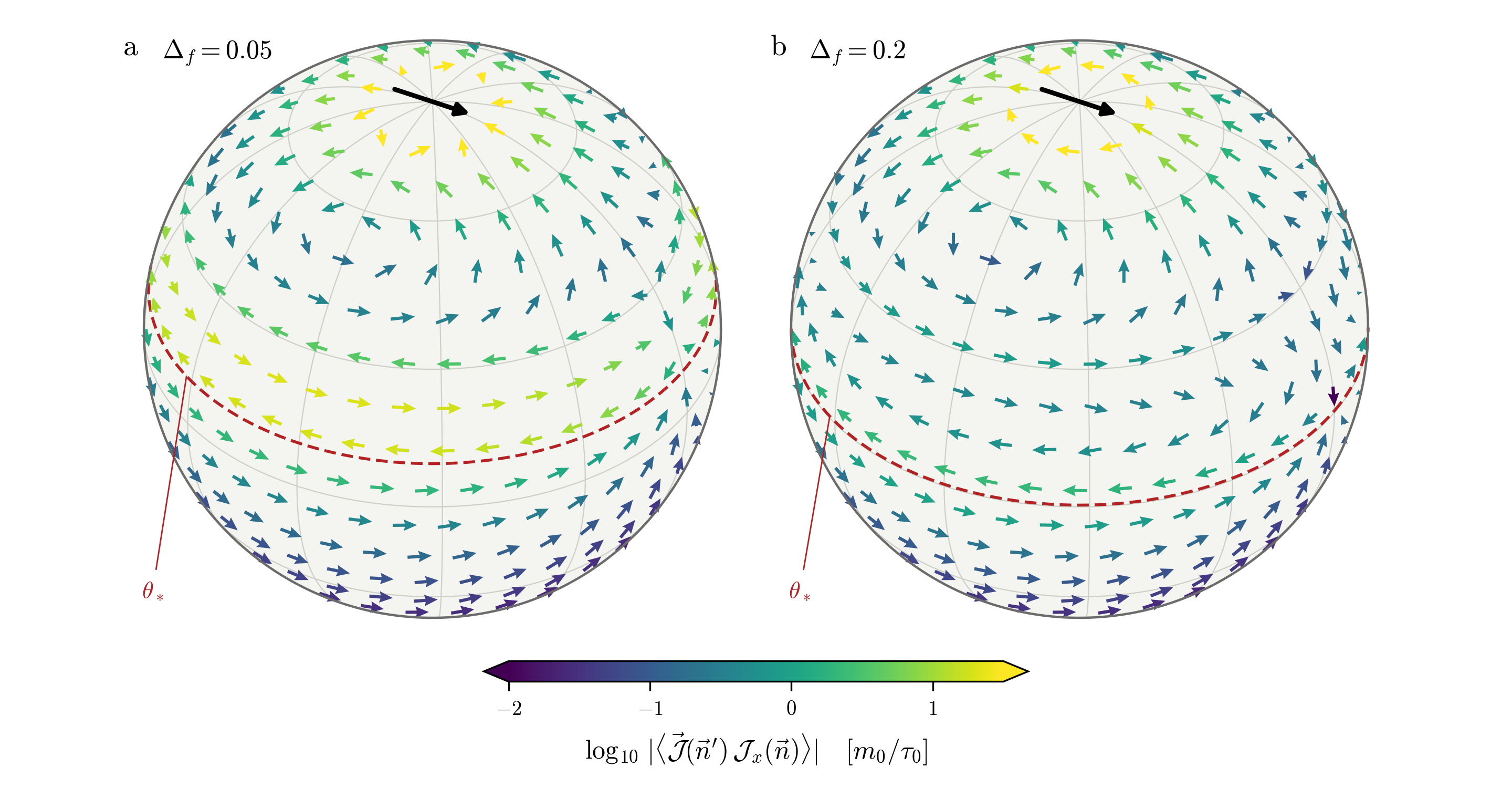}
\caption{Polarization pattern of the angular momentum correlator on the sphere of detectors at rapidity $\zeta=\zeta'=1.5$, for $\Delta_f=0.05$ (a) and $\Delta_f=0.2$ (b), with the same parameters and model of the quench as in fig.~\ref{fig:EEsmooth} and transverse kernel $\kappa_T(\nu)=(m_0/2\tau_0)(2+\nu^2)^{1/2}$.   The black arrow marks a reference detector at ${\vec n}$, with ${\vec{\cal J}}({\vec n})$ taken along the ${\hat x}$ direction.   At each point ${\vec n}'$, the arrows show the direction of $\langle{\vec{\cal J}}({\vec n}')\,{\cal J}_x({\vec n})\rangle$, and the color its magnitude in units of $m_0/\tau_0$.   The dashed circle is the sound horizon at angle $\theta_*$ from the reference detector.  No arrows are drawn within a few degrees of $\theta=0$ and of $\theta_*$, where the result is dominated by modes with $\nu\gg 1$.}
\label{fig:JJsmooth}
\end{figure}

 A similar asymptotic analysis in the $\langle {\cal J} {\cal J}'\rangle$ channel yields the following $s\gg s_*$ results, with the assumption that $\kappa_{L,T}(\nu)$ have singularities on the $\mbox{Im}\nu>0$ axis, with behavior of the form
 \begin{eqnarray}
\kappa_T(\nu)\simeq \kappa_{T_0}(\nu^2+\nu_{T_0}^2)^{p_T}, & \kappa_L(\nu)\simeq \kappa_{L_0}(\nu^2+\nu_{L_0}^2)^{p_L},
 \end{eqnarray}
near their singularities closest to the real axis\footnote{In Eqs.~(\ref{eq:w1as}), (\ref{eq:w2as}) we assume $\nu_{L_0}>1$.  For $\nu_{L_0}<1$, the leading longitudinal contribution is still given by the last term in each equation below. The presence of a subleading contribution from the kinematic pole at $\nu=i$ depends on the analytic structure of the kernel.}
\begin{eqnarray}
\label{eq:w1as}
w_1(s)&\simeq&{2\over\pi}\left[\kappa_L(i)-\kappa_T(0)\right]e^{-3s}+{1+\nu_{T_0}\over 2\nu_{T_0}}{\kappa_{T_0}e^{-(1+\nu_{T_0})s}\over \pi \Gamma(-p_T)}\left({2\nu_{T_0}\over s}\right)^{1+p_T}\\
\nonumber
& &{}+{2\over 1-\nu_{L_0}}\,{e^{-(2+\nu_{L_0})s}\over\pi}\left[{\mathsf{C}^2(i\nu_{L_0})\over 8\kappa_{L_0}\Gamma(p_L)}\left({2\nu_{L_0}\over s}\right)^{1-p_L}+{\kappa_{L_0}\mathsf{D}^2(i\nu_{L_0})\over 2\Gamma(-p_L)}\left({2\nu_{L_0}\over s}\right)^{1+p_L}\right],
\end{eqnarray}
\begin{eqnarray}
\label{eq:w2as}
w_2(s)&\simeq&{12\over\pi}\left[\kappa_L(i)-\kappa_T(0)\right]e^{-4s}+{1+\nu_{T_0}\over \nu_{T_0}}{\kappa_{T_0}e^{-(2+\nu_{T_0})s}\over \pi \Gamma(-p_T)}\left({2\nu_{T_0}\over s}\right)^{1+p_T}\\
\nonumber
& &{}+{4(2+\nu_{L_0})\over 1-\nu_{L_0}}\,{e^{-(3+\nu_{L_0})s}\over\pi}\left[{\mathsf{C}^2(i\nu_{L_0})\over 8\kappa_{L_0}\Gamma(p_L)}\left({2\nu_{L_0}\over s}\right)^{1-p_L}+{\kappa_{L_0}\mathsf{D}^2(i\nu_{L_0})\over 2\Gamma(-p_L)}\left({2\nu_{L_0}\over s}\right)^{1+p_L}\right],
\end{eqnarray}
for $\nu_{L_0}\neq 1$.  If  $\nu_{L_0}=1$, we have instead
\begin{eqnarray}
\nonumber
w_1(s)&\simeq&-{2\over\pi}\kappa_T(0)e^{-3s}+{1+\nu_{T_0}\over 2\nu_{T_0}}{\kappa_{T_0}e^{-(1+\nu_{T_0})s}\over \pi \Gamma(-p_T)}\left({2\nu_{T_0}\over s}\right)^{1+p_T}\\
& &{}+{2e^{-3s}\over\pi}\left[{\kappa_{L_0}\over\Gamma(1-p_L)}\,\left({2\over s}\right)^{p_L}+{\mathsf{c}^2(i)\over 4\kappa_{L_0}\Gamma(p_L-1)}\left({2\over s}\right)^{2-p_L}\right],
\end{eqnarray}
with $\mathsf{c}(\nu)\equiv\mathsf{C}(\nu)/(1+\nu^2)$, and 
\begin{eqnarray}
\nonumber
w_2(s)&\simeq&-{12\over\pi}\kappa_T(0)e^{-4s}+{1+\nu_{T_0}\over \nu_{T_0}}{\kappa_{T_0}e^{-(2+\nu_{T_0})s}\over \pi \Gamma(-p_T)}\left({2\nu_{T_0}\over s}\right)^{1+p_T}\\
& &{}+{12e^{-4s}\over\pi}\left[{\kappa_{L_0}\over\Gamma(1-p_L)}\,\left({2\over s}\right)^{p_L}+{\mathsf{c}^2(i)\over 4\kappa_{L_0}\Gamma(p_L-1)}\left({2\over s}\right)^{2-p_L}\right].
\end{eqnarray}
The $S$-matrix elements appearing in these results are explicitly given by
\begin{eqnarray}
\mathsf{C}(\nu) &=&-{m_0\over\tau_0}\left(\frac{\tau_f}{\tau_0}\right)^{-\alpha_0}\!\!\epsilon^2_\nu\left({1\over 3(1+\cs^2)}\cos\beta_\nu\eta_f+\left\{1-{\alpha_0\over 3(1+\cs^2)}\right\}\frac{\sin\beta_\nu\eta_f}{\beta_\nu}\right),\\
\mathsf{D}(\nu) &=&\left(\frac{\tau_f}{\tau_0}\right)^{-\alpha_0}\!\!\left(\cos\beta_\nu\eta_f+\left\{\alpha_0-{\epsilon^2_\nu\over 3(1+\cs^2)}\right\}\frac{\sin\beta_\nu\eta_f}{\beta_\nu}\right).
\end{eqnarray}
The structure of the $\langle{\vec{\cal J}}{\vec{\cal J}}'\rangle$ correlator for detectors at finite separation is illustrated in fig.~\ref{fig:JJsmooth}, in the same model of the quench as in fig.~\ref{fig:EEsmooth}.

\subsubsection{Structure of correlators on the celestial sphere}
\label{sec:2D}

In the case where the singularities of the wavefunction kernels lie on the positive imaginary axis, we saw in the previous section that the large-$s$ asymptotics of the observables have a simple functional form, decaying as exponentials times powers of $s$.  We note here that taking the $s \rightarrow\infty$ limit in such a way that both $\zeta,\zeta'\rightarrow\infty$ simultaneously sends both detectors to the celestial sphere $S^2=\partial\Hthree$ that lives on the conformal boundary of hyperbolic space.   In this limit $X\rightarrow {1\over 2} e^\zeta P$,  $X'\rightarrow {1\over 2} e^{\zeta'} P'$ with $P,P'\in\partial\Hthree$ null embedding space vectors of the form $P=(1,{\vec n}\in S^2)$, $P'=(1,{\vec n}'\in S^2)$.   The geodesic distance becomes $s\rightarrow \ln\left(-{P\cdot P'\over\mu^2}\right)$, $\mu^2\equiv 2 e^{-\zeta-\zeta'}$, and the boundary correlators on the celestial sphere have the suggestive form, e.g.
\begin{equation}
\langle {\cal E}(P) {\cal E}(P')\rangle_c =   {c_{\cal E} (\mu)\over (-2 P\cdot P')^{\Delta_{\cal E}}}\times\ln^{p-1}\left(-{P\cdot P'\over\mu^2}\right),
\end{equation}
for the energy correlator.   Here $\Delta_{\cal E}=1+\nu_0$, and $\nu_0$ and $p$ are the parameters of the kernel $\kappa_L(\nu)$ introduced above Eq.~(\ref{eq:Casneq1}), with $\nu_0\neq 1$ and $p>0$. In this form, the result resembles the two-point function of a composite operator of a QFT on $S^2$.   The scale $\mu$ plays the role of a renormalization scale, and evolution in rapidity plays the role of RG running, with the IR reached on the conformal boundary at $\zeta,\zeta'\rightarrow\infty$. 

In the particular case $p=1$, $\langle {\cal E}(P) {\cal E}(P')\rangle_c$ takes the form of a CFT two-point function, of a conformal primary ${\cal E}(P)$ of scaling dimension $\Delta_{\cal E}$.   Indeed, if the longitudinal sector initial state wavefunction is taken to be a local Gaussian functional for a massive scalar on $\Hthree=$Euclidean AdS${}_3$,
\begin{equation}
\ln |\Psi_0[{\vec\pi}]|^2\supset-{1\over 2}\int_{\Hthree} d^3{\vec X}\sqrt{h} \phi({\vec X})\left(-\nabla^2 + m_L^2\right) \phi({\vec X}),
\end{equation}
with $\phi\sim\nabla\cdot{\vec\pi}$ proportional to the initial density fluctuation, Eq.~(\ref{eq:Casneq1}) with $\kappa_L\propto (1+\nu^2) (1+\nu^2 +m_L^2)$ implies that ${\cal E}(P)$ is a composite primary operator ${\cal O}_{L}$ of dimension $\Delta_{\cal E}=1+\sqrt{1+m_L^2}$.  Note that even though ${\cal E}$ is related to the energy-momentum tensor of the bulk fluid, it does not correspond to a generator of the conformal symmetries of the boundary, and therefore bears no relation to the ``dual'' stress-tensor living on the celestial sphere.  As such its scaling dimension is neither protected nor expected to be canonical.

The boundary limit $\langle {\vec{\cal J}}(P) {\vec{\cal J}'}(P')\rangle$ of the bulk angular momentum two-point function also suggests a CFT interpretation. The initial Gaussian wavefunction in this case is more naturally written in terms of the transverse part of the initial velocity field ${\vec v}_T({\vec X})={\dot{\vec\pi}}_T({\vec X})\propto-i\left[{\delta/\delta\vec\pi({\vec X})}\right]_T$, whose curl is the vorticity ${\vec\omega}=\nabla\times{\vec v}_T$, and has the form
\begin{equation}
\ln |\Psi_0[{\vec\pi}]|^2 \supset-{1\over 2}\int_{\Hthree} d^3{\vec X}\sqrt{h}\left( {\vec\omega}^2({\vec X}) +m^2_T\, {\vec v}_T^2({\vec X})\right),
\end{equation}
i.e. that of a Proca field of mass $m_T$ on $\Hthree$, with the vorticity playing the role of the field strength.  One then finds that the boundary limit $\langle {\vec{\cal J}}(P) {\vec{\cal J}'}(P')\rangle$ is a sum of three terms, each of which has the form of the two-point function of a vector operator of definite scaling dimension $\Delta_i$ on the celestial sphere.   The first is a spin-1 primary operator $J^a$, with dimension $\Delta_J=1+m_T$ related to the Proca mass by the standard AdS/CFT dictionary.   The other two are descendants of the form $\epsilon^{ab}\partial_b {\cal O}$ of scalar primary operators: the operator ${\cal O}_L$ that appears in $\langle{\cal E}{\cal E}'\rangle$, and an operator ${\cal O}_2$ of dimension two, which arises from the restriction of the Proca field to its transverse modes.   The descendant terms are trivially conserved topological currents on $S^2$, while the spin-1 primary  $J^a$ is divergence free only in the $m_T\rightarrow 0$ limit, corresponding to a conserved current of canonical dimension $\Delta_J\rightarrow 1$.

How seriously should one take the emergence of boundary observables with a 2D field theory interpretation in this setup?   First of all,  it is only for kernels which are analytic in the first quadrant of the complex-$\nu$ plane that our detector observables have a large rapidity limit that resembles the correlators of a boundary QFT.   On the other hand, besides positivity,  there are no other constraints on the form of the wavefunction, not even $O(3,1)$ invariance, and we see no reason why dynamics alone selects kernels $\kappa_{L,T}(\nu)$ of the requisite form.   It therefore seems more likely that the features resembling those of an $O(3,1)$-invariant boundary theory are simply a consequence of harmonic analysis on $\Hthree$, together with a choice of initial Gaussian state $|\psi_0\rangle$ with a kernel of the above type.   Whether the observation that two-point correlators have the kinematic features of a 2D QFT has any content would require including non-Gaussianities, both in the initial state and due to interaction terms in Eq.~(\ref{eq:s}), and seeing if the three- or higher-point detector correlators in Milne hydrodynamics reduce to those one would expect of an $O(3,1)$-invariant boundary theory.

 \section{The conformal case}
\label{sec:conformal}

We now consider the conformal fluid, $c_s^2=1/3$.   In this case the fluid action is Weyl invariant, and because the Milne metric is conformal to the static spacetime $\mathbb{R}\times\Hthree$, with time coordinate $\eta=\ln\tau/\tau_0$, the fluctuations evolve as they would about a static fluid on $\Hthree$.   The background energy density scales as ${\bar\rho}\propto\tau^{-4}$, so that the combination
\begin{equation}
\label{eq:w0}
{\bar w}_0\equiv({\bar\rho}+{\bar p})\tau^4
\end{equation}
is independent of time.   The loop-counting parameter of the effective theory is $\hbar/{\bar w}_0$.   For $c_s^2\neq 1/3$ the same combination scales as $\tau^{1-3c_s^2}$, and the fluctuations of the flux relative to its background value either decay or grow as $R\rightarrow\infty$.   This is the reason we introduced a quench in the previous section.   In the conformal fluid the quench is not needed.   The ratio of the expansion rate $1/\tau$ to the microscopic scale ${\bar\rho}^{1/4}$ is also constant, so the hydrodynamic description is as accurate at the position of the detectors as it is at $\tau=\tau_0$, and the detectors can measure the flux of the conformal fluid directly.

The dependence of the correlators on $R$ is fixed by the symmetries of $\mathbb{R}\times\Hthree$.   A static detector at $|{\vec x}|=R$ sees the fluid element with rapidity $\zeta$ at $\tau=R/\sinh\zeta$, and changing $R$ at fixed $\zeta$ is a translation in $\eta$.   Correlators of the normalized flux can then depend on $R$ only through the time dependence of the state $|\psi_0\rangle$.   In sec.~\ref{sec:noquench} we compute the two-point functions of the energy and angular momentum detectors, and show that this dependence disappears as $R\rightarrow\infty$.   In sec.~\ref{sec:largeQ} we use these results to make contact with conformal collider observables in states of large $U(1)$ charge.

\subsection{Detector correlators without a quench}
\label{sec:noquench}

We use the detectors defined in the previous section, now placed directly in the conformal fluid.   The background energy distribution at fixed $\zeta$ is
\begin{equation}
\label{eq:confE}
\overline{{dE\over d\zeta d\Omega}}={R^3\over\sinh^2\zeta}{\bar F}_{\cal O}={{\bar w}_0\over R}\sinh^3\zeta\cosh\zeta.
\end{equation}
The factor of $1/R$ is due to the work done by the pressure during the expansion, which lowers the energy in a comoving volume as $1/\tau$.   It is common to the background and to the fluctuations, and cancels in the normalized distribution ${\cal E}({\vec n},\zeta)=F_{\cal O}/{\bar F}_{\cal O}$.   To linear order in the fluctuations,
\begin{equation}
\label{eq:confflux}
{\cal E}({\vec n},\zeta)=1+{4\over 3}\nabla\cdot\Pi-2\coth 2\zeta\,\partial_\eta\pi^\zeta,
\end{equation}
where $\pi^\zeta=(\partial X_M/\partial\zeta)\Pi^M$, and the right hand side is evaluated on the worldline of the detector,
\begin{equation}
\label{eq:etaR}
\eta=\ln{R\over\tau_0}-\ln\sinh\zeta.
\end{equation}
For two detectors at the same $R$, the difference $\eta-\eta'=\ln(\sinh\zeta'/\sinh\zeta)$ is independent of $R$, while the sum $\eta+\eta'$ grows as $2\ln R$.

For $c_s^2=1/3$ we have $\alpha_0=0$, $\beta_\nu=\epsilon_\nu=\sqrt{(1+\nu^2)/3}$ and $m(\tau)={\bar w}_0\tau$.   In terms of $\kappa_{L,T}(\nu)={1\over 2}{\bar w}_0{\hat\kappa}_{L,T}(\nu)$, the mode functions in Eq.~(\ref{eq:psiL}) become
\begin{equation}
\label{eq:confmodes}
\psi_{\nu_L}(\eta)={1\over\sqrt{4{\bar w}_0{\hat\kappa}_L}}\left[\cos(\epsilon_\nu\eta)-i{{\hat\kappa}_L\over\epsilon_\nu}\sin(\epsilon_\nu\eta)\right],\qquad
\psi_{\nu_T}(\eta)={1-i{\hat\kappa}_T\eta\over\sqrt{4{\bar w}_0{\hat\kappa}_T}}.
\end{equation}
The amplitude of the $L$-modes is constant in time.   Their contribution to the Wightman function is
\begin{eqnarray}
\nonumber
\psi_{\nu_L}(\eta)\psi^*_{\nu_L}(\eta')&=&{1\over 4{\bar w}_0\epsilon_\nu}\left[(1+N_\nu)e^{-i\epsilon_\nu(\eta-\eta')}+N_\nu e^{i\epsilon_\nu(\eta-\eta')}\right]\\
\label{eq:confpsi}
& &{}+{1\over 8{\bar w}_0}\left({1\over{\hat\kappa}_L}-{{\hat\kappa}_L\over\epsilon_\nu^2}\right)\cos(\epsilon_\nu(\eta+\eta')),
\end{eqnarray}
where
\begin{equation}
\label{eq:Nnu}
N_\nu={({\hat\kappa}_L-\epsilon_\nu)^2\over 4\epsilon_\nu{\hat\kappa}_L}
\end{equation}
is the average number of phonons per mode in the state $|\psi_0\rangle$.   All of the dependence on $R$ is in the second line of Eq.~(\ref{eq:confpsi}).   As $R\rightarrow\infty$ its phase oscillates rapidly as a function of $\nu$, and the integral over $\nu$ is dominated by the stationary point at $\nu=0$, where $\epsilon_\nu\approx(1+\nu^2/2)/\sqrt{3}$.   Since the $L$-sector bi-harmonic functions vanish as $\nu^2$ at this point, the contribution of the second line to correlators at separated points decays as $[\ln(R/\tau_0)]^{-3/2}$ for any ${\hat\kappa}_L(\nu)$ that is smooth and non-zero at $\nu=0$.   In the limit $R\rightarrow\infty$ the $L$-sector correlators are therefore finite, independent of $R$, and depend on the initial state only through $N_\nu$.   For ${\hat\kappa}_L(\nu)=\epsilon_\nu$, which is the ground state of the phonons on $\mathbb{R}\times\Hthree$, we have $N_\nu=0$ and the second line vanishes identically.   In this state the correlators are independent of $R$ for any value of $R$.

We can now write the energy two-point function.   For the $L$-modes we set $\Pi^M_L=\nabla^M\psi$, and use the equation of motion $\partial_\eta^2\psi={1\over 3}\nabla^2\psi$ in Eq.~(\ref{eq:confflux}) to obtain
\begin{equation}
\label{eq:confD}
{\cal E}({\vec n},\zeta)-1=4{\cal L}^{\cal O}_\zeta\,\partial_\eta\psi,\qquad {\cal L}^{\cal O}_\zeta=\partial_\eta-{1\over 2}\coth 2\zeta\,\partial_\zeta.
\end{equation}
To compute the correlator of ${\cal E}$ we need the two-point function of $\partial_\eta\psi$.   We start from the two-point function of $\Pi^M_L$,
\begin{equation}
\label{eq:PiLconf}
\langle\Pi^M_L(\eta,X)\Pi^N_L(\eta',X')\rangle=\int_0^\infty{d\nu\over 2\pi}\,\psi_{\nu_L}(\eta)\psi^*_{\nu_L}(\eta')\,\Omega^{MN}_{\nu_L}(X,X').
\end{equation}
The $L$-sector bi-harmonic function defined in sec.~\ref{sec:harmonics} is $\Omega^{MN}_{\nu_L}(X,X')=\nabla^M_X\nabla^N_{X'}\Omega_\nu(s)/(1+\nu^2)$, where $s$ is the geodesic distance between $X$ and $X'$.   Because $\Pi^M_L=\nabla^M\psi$, we can remove the two gradients from both sides to obtain
\begin{equation}
\label{eq:psipsi}
\langle\psi(\eta,X)\psi(\eta',X')\rangle=\int_0^\infty{d\nu\over 2\pi}\,\psi_{\nu_L}(\eta)\psi^*_{\nu_L}(\eta')\,{\Omega_\nu(s)\over 1+\nu^2}.
\end{equation}
As $R\rightarrow\infty$ only the first line of Eq.~(\ref{eq:confpsi}) contributes.   Acting with $\partial_\eta\partial_{\eta'}$ on the exponentials $e^{\mp i\epsilon_\nu(\eta-\eta')}$ gives a factor of $\epsilon_\nu^2=(1+\nu^2)/3$, which cancels the denominator in Eq.~(\ref{eq:psipsi}).   The result is
\begin{equation}
\label{eq:dpsi}
\langle\partial_\eta\psi(\eta,X)\,\partial_{\eta'}\psi(\eta',X')\rangle={1\over 3{\bar w}_0}\,{\cal G}(\eta-\eta',s),
\end{equation}
with
\begin{equation}
\label{eq:calG}
{\cal G}(\eta,s)={1\over 2}\int_0^\infty{d\nu\over 2\pi}{1\over 2\epsilon_\nu}\left[(1+N_\nu)e^{-i\epsilon_\nu\eta}+N_\nu e^{i\epsilon_\nu\eta}\right]\Omega_\nu(s).
\end{equation}
From Eq.~(\ref{eq:confD}), each detector contributes a factor of $4{\cal L}^{\cal O}_\zeta$, and the $L$-sector contribution to the connected energy correlator is
\begin{equation}
\label{eq:EEconfL}
\langle{\cal E}({\vec n},\zeta){\cal E}({\vec n'},\zeta')\rangle_{c,L}={16\over 3{\bar w}_0}{\cal L}^{\cal O}_\zeta{\cal L}^{\cal O}_{\zeta'}{\cal G}(\eta-\eta',s).
\end{equation}
Here $\eta-\eta'$ is set to $\ln(\sinh\zeta'/\sinh\zeta)$ after taking the derivatives.
The correlator is real when $s>|\eta-\eta'|/\sqrt{3}$, i.e. when the two measurements are outside of each other's sound cone.   Inside the sound cone it is also well defined, but the two measurements do not commute.   The correlator then has an imaginary part, which is given by the commutator and at this order does not depend on the initial state.

The real part depends on the initial state through $N_\nu$.   The simplest case is the ground state of the phonons, $N_\nu=0$, for which the integral in Eq.~(\ref{eq:calG}) can be done in closed form.   The result is given in Eq.~(\ref{eq:GH3}) below.   Two other examples, with $N_\nu\neq 0$, are discussed in secs.~\ref{sec:example} and~\ref{sec:thermal}.

The $T$-modes have $\nabla\cdot\Pi_T=0$ and enter Eq.~(\ref{eq:confflux}) through $\partial_\eta\pi^\zeta$.   From Eq.~(\ref{eq:confmodes}), $\partial_\eta\psi_{\nu_T}$ is independent of time, and we find
\begin{equation}
\label{eq:EEconfT}
\langle{\cal E}({\vec n},\zeta){\cal E}({\vec n'},\zeta')\rangle_{c,T}={1\over{\bar w}_0}\coth 2\zeta\coth 2\zeta'\,{\partial X_M\over\partial\zeta}{\partial X'_N\over\partial\zeta'}\int_0^\infty{d\nu\over 2\pi}\,{\hat\kappa}_T(\nu)\,\Omega^{MN}_{\nu_T}(X,X'),
\end{equation}
which is independent of $R$ for any value of $R$.   The energy detectors in the conformal fluid are thus sensitive to vortices.   In the previous section this contribution was absent, because the velocity of the $T$-modes redshifts to zero during the free-streaming phase.   The full connected correlator is the sum of Eqs.~(\ref{eq:EEconfL}) and~(\ref{eq:EEconfT}).

The angular momentum detectors can be treated in the same way.   The pressure acts on the sphere $|{\vec x}|=R$ in the radial direction and exerts no torque about the origin.   The angular momentum distribution then has the same form as Eq.~(\ref{eq:jay}),
\begin{equation}
\label{eq:confJ}
{\cal J}^i(\zeta,{\vec n})=-\sinh^2\zeta\cosh\zeta\,({\vec X}\times{\vec P}(\eta,X))^I,
\end{equation}
where ${\vec P}_\infty$ is replaced by the canonical momentum $P^M=m(\tau){\dot\Pi}^M={\bar w}_0\,\partial_\eta\Pi^M$ at the time $\eta$ when the fluid element reaches the detector.
There is no overall power of $R$ in this expression, and no normalization is needed.   As $R\rightarrow\infty$,
\begin{equation}
\label{eq:confPP}
\langle P^M(\eta,X)P^N(\eta',X')\rangle=\int_0^\infty{d\nu\over 2\pi}\left[S^P_L(\nu)\,\Omega^{MN}_{\nu_L}(X,X')+S_T(\nu)\,\Omega^{MN}_{\nu_T}(X,X')\right],
\end{equation}
with
\begin{equation}
\label{eq:confS}
S^P_L(\nu)={{\bar w}_0\epsilon_\nu\over 4}\left[(1+N_\nu)e^{-i\epsilon_\nu(\eta-\eta')}+N_\nu e^{i\epsilon_\nu(\eta-\eta')}\right],\qquad S_T(\nu)={{\bar w}_0\over 4}{\hat\kappa}_T(\nu).
\end{equation}
The correlator $\langle{\cal J}_h{\cal J}_{h'}\rangle$ in the helicity basis follows from Eq.~(\ref{eq:jj}), with the functions $w_{1,2}$ defined by the decomposition of Eq.~(\ref{eq:confPP}) into the invariant tensors of Eq.~(\ref{eq:ff}).

In the conformal fluid, the two-point functions of both detectors therefore have a finite limit as $R\rightarrow\infty$ that follows from the hydrodynamic evolution alone.   They are determined by the two functions $N_\nu$ and ${\hat\kappa}_T(\nu)$, which characterize the initial state.
 
\subsubsection{Example: a state without spatial correlations}
\label{sec:example}

As an explicit example we consider constant kernels, ${\hat\kappa}_L(\nu)={\hat\kappa}_L$ and ${\hat\kappa}_T(\nu)={\hat\kappa}_T$.   For ${\hat\kappa}_L={\hat\kappa}_T={\hat\kappa}$ the completeness relations of sec.~\ref{sec:harmonics} give
\begin{equation}
\label{eq:Klocal}
K^{MN}(X,Y)={1\over 2}{\bar w}_0{\hat\kappa}\,\delta^{MN}(X,Y),
\end{equation}
and the wavefunction in Eq.~(\ref{eq:psi}) is a product of independent Gaussians, one for each point on $\Hthree$.   The fluid elements are uncorrelated at $\tau=\tau_0$, and all of the correlations measured by the detectors at separated points are generated by the hydrodynamic evolution.

We start with the $L$-sector.   Inserting Eq.~(\ref{eq:Nnu}) into Eq.~(\ref{eq:calG}) we obtain
\begin{equation}
\label{eq:Gconst}
{\cal G}(\eta,s)={1\over 8}\int_0^\infty{d\nu\over 2\pi}\left[{1\over{\hat\kappa}_L}+{{\hat\kappa}_L\over\epsilon_\nu^2}\right]\cos(\epsilon_\nu\eta)\,\Omega_\nu(s)-{i\over 4}\int_0^\infty{d\nu\over 2\pi}{\sin(\epsilon_\nu\eta)\over\epsilon_\nu}\,\Omega_\nu(s).
\end{equation}
Inside the sound cone these integrals give Bessel functions.   For simplicity we consider only the region outside of the sound cone, $s>|\eta|/\sqrt{3}$, which includes all pairs of detectors at equal rapidity.   In this region the last integral vanishes, because it is proportional to the commutator of the phonon field at two points that cannot be connected by sound.   The integral multiplying $1/{\hat\kappa}_L$ is the derivative of the last one with respect to $\eta$, and therefore also vanishes.   The integral multiplying ${\hat\kappa}_L$ satisfies
\begin{equation}
\label{eq:Cder}
{\partial\over\partial\eta}\int_0^\infty{d\nu\over 2\pi}{\cos(\epsilon_\nu\eta)\over\epsilon_\nu^2}\,\Omega_\nu(s)=-\int_0^\infty{d\nu\over 2\pi}{\sin(\epsilon_\nu\eta)\over\epsilon_\nu}\,\Omega_\nu(s)=0,
\end{equation}
and is independent of $\eta$.   Its value can be computed at $\eta=0$,
\begin{equation}
\label{eq:Czero}
\int_0^\infty{d\nu\over 2\pi}{\Omega_\nu(s)\over\epsilon_\nu^2}={3\over\pi^2\sinh s}\int_0^\infty d\nu\,{\nu\sin\nu s\over 1+\nu^2}={3\over 2\pi}\left(\coth s-1\right).
\end{equation}
The result is
\begin{equation}
\label{eq:Gcoth}
{\cal G}(\eta,s)={3{\hat\kappa}_L\over 16\pi}\left(\coth s-1\right),\qquad s>{|\eta|\over\sqrt{3}},
\end{equation}
which is proportional to the Green's function $G(X,X')=(\coth s-1)/2\pi$ of the scalar Laplacian on $\Hthree$.   Because ${\cal G}$ does not depend on $\eta$, the time derivatives in Eq.~(\ref{eq:EEconfL}) vanish, and
\begin{equation}
\label{eq:LLG}
{\cal L}^{\cal O}_\zeta{\cal L}^{\cal O}_{\zeta'}{\cal G}={1\over 4}\coth 2\zeta\coth 2\zeta'\,{\partial^2{\cal G}\over\partial\zeta\partial\zeta'}.
\end{equation}
In the $T$-sector the kernel ${\hat\kappa}_T$ can be taken out of the integral in Eq.~(\ref{eq:EEconfT}).   The remaining integral is the completeness relation of the $T$ harmonics given in sec.~\ref{sec:harmonics}, and is equal to the projector $\delta_T^{MN}(X,X')=h^{MN}\delta_{\Hthree}(X,X')-\delta_L^{MN}(X,X')$.   At separated points the first term vanishes, and from Eq.~(\ref{eq:Lcomp}) we have $\delta_T^{MN}(X,X')=-\nabla^M_X\nabla^N_{X'}G(X,X')$.   Adding the two contributions, we find for $R\rightarrow\infty$ and $s>|\eta-\eta'|/\sqrt{3}$
\begin{equation}
\label{eq:EElocal}
\langle{\cal E}({\vec n},\zeta){\cal E}({\vec n'},\zeta')\rangle_c={{\hat\kappa}_L-2{\hat\kappa}_T\over 4\pi{\bar w}_0}\coth 2\zeta\coth 2\zeta'\,{\partial^2\over\partial\zeta\partial\zeta'}\coth s,
\end{equation}
with $\cosh s=\cosh\zeta\cosh\zeta'-\sinh\zeta\sinh\zeta'\cos\theta$.   For detectors at equal rapidity, $\zeta=\zeta'$, this is
\begin{equation}
\label{eq:EElocaleq}
\langle{\cal E}({\vec n},\zeta){\cal E}({\vec n'},\zeta)\rangle_c={{\hat\kappa}_L-2{\hat\kappa}_T\over 4\pi{\bar w}_0}\,\coth^2 2\zeta\;{1+\cosh s+(2\cosh s-1)(1-\cos\theta)\cosh^2\zeta\over\left[(1-\cos\theta)\sinh^2\zeta\right]^{3/2}(1+\cosh s)^{5/2}},
\end{equation}
where $\cosh s=1+(1-\cos\theta)\sinh^2\zeta$. At equal rapidity the phonon contribution is positive and the vortex contribution is negative for all $\theta$.

The relative factor of $-2$ can be understood as follows.   Consider ${\hat\kappa}_L={\hat\kappa}_T={\hat\kappa}$.   At $\tau=\tau_0$ the two-point function of $\partial_\eta\Pi^M$ is ${\hat\kappa}(\delta_L^{MN}+\delta_T^{MN})/4{\bar w}_0$.   At separated points $\delta_L^{MN}=\nabla^M_X\nabla^N_{X'}G$ and $\delta_T^{MN}=-\nabla^M_X\nabla^N_{X'}G$, and their sum vanishes because the fluid elements are initially uncorrelated.   At later times the contribution of the $T$-modes is unchanged, since $\partial_\eta\Pi_T$ is conserved.   The initial velocity of each $L$-mode evolves as $\cos(\epsilon_\nu\eta)$, and as $R\rightarrow\infty$ the product $\cos(\epsilon_\nu\eta)\cos(\epsilon_\nu\eta')$ can be replaced by ${1\over 2}\cos(\epsilon_\nu(\eta-\eta'))$.   The contribution of the $L$-modes is then half of its initial value, and at separated points the sum is proportional to ${\hat\kappa}_L-2{\hat\kappa}_T$.

In the collinear limit $\theta\rightarrow 0$ with $\zeta=\zeta'$, Eq.~(\ref{eq:EElocaleq}) scales as
\begin{equation}
\label{eq:EElocalcol}
\langle{\cal E}{\cal E}\rangle_c\rightarrow{{\hat\kappa}_L-2{\hat\kappa}_T\over 4\pi{\bar w}_0}{\coth^2 2\zeta\over(\theta\sinh\zeta)^3}.
\end{equation}
For the ground state of the phonons with ${\hat\kappa}_T\rightarrow 0$, Eqs.~(\ref{eq:EEconfL}) and~(\ref{eq:GH3}) give instead
\begin{equation}
\label{eq:EEvaccol}
\langle{\cal E}{\cal E}\rangle_{c}\rightarrow{2\over\sqrt{3}\pi^2{\bar w}_0}{\coth^2 2\zeta-{4\over 3}\over(\theta\sinh\zeta)^4}.
\end{equation}
The power of $\theta$ is thus a direct probe of the initial state, in the range where $\theta\sinh\zeta$ is small but larger than the short distance cutoff of the hydrodynamic description.

The angular momentum correlator is obtained in the same way.   For the state considered here, the functions $w_{1,2}$ in Eq.~(\ref{eq:jj}) are
\begin{equation}
\label{eq:wlocal}
w_1(s)={{\bar w}_0\over 16\pi}{{\hat\kappa}_L-2{\hat\kappa}_T\over\sinh^3 s},\qquad w_2(s)={3{\bar w}_0\over 16\pi}{({\hat\kappa}_L-2{\hat\kappa}_T)\cosh s\over\sinh^5 s}.
\end{equation}

\subsubsection{Example: a thermal state}
\label{sec:thermal}

As a second example we consider a fluid at non-zero temperature.   In the conformal fluid the temperature decreases as $T\propto 1/\tau$, and the combination ${\hat T}\equiv T\tau$ is constant.   On $\mathbb{R}\times\Hthree$ this is a static fluid at temperature ${\hat T}$.   The phonons can be placed in a thermal state, and we compute their contribution first.   The vortex modes do not have a normalizable thermal state.   We add them at the end of this section, in a Gaussian state with the same distribution of momenta as in thermal equilibrium.

The $L$-modes are described by the density matrix $e^{-H_L/{\hat T}}$, where $H_L$ generates translations in $\eta$.   Their contribution to the Wightman function is the first line of Eq.~(\ref{eq:confpsi}) with
\begin{equation}
\label{eq:Nth}
N_\nu={1\over e^{\epsilon_\nu/{\hat T}}-1}.
\end{equation}
To evaluate ${\cal G}$ in Eq.~(\ref{eq:calG}) for $s>|\eta|/\sqrt{3}$, i.e. outside of the sound cone, we write
\begin{equation}
\label{eq:cossin}
(1+N_\nu)e^{-i\epsilon_\nu\eta}+N_\nu e^{i\epsilon_\nu\eta}=(1+2N_\nu)\cos(\epsilon_\nu\eta)-i\sin(\epsilon_\nu\eta).
\end{equation}
As in sec.~\ref{sec:example}, the second term is proportional to the commutator of the phonon field, and its contribution to ${\cal G}$ vanishes outside of the sound cone.   In the first term we use the expansion
\begin{equation}
\label{eq:cothsum}
1+2N_\nu=\coth{\epsilon_\nu\over 2{\hat T}}={2{\hat T}\over\epsilon_\nu}+\sum_{n=1}^\infty{4{\hat T}\epsilon_\nu\over\epsilon_\nu^2+(2\pi n{\hat T})^2}.
\end{equation}
The integral over $\nu$ can then be done term by term, in the same way as in sec.~\ref{sec:example}, and we find
\begin{equation}
\label{eq:Gth}
{\cal G}(\eta,s)={3{\hat T}\over 4\pi}\left(\coth s-1\right)+{3{\hat T}\over 2\pi\sinh s}\sum_{n=1}^\infty e^{-\mu_n s}\cosh(2\pi n{\hat T}\eta),\qquad \mu_n=\sqrt{1+12\pi^2n^2{\hat T}^2}.
\end{equation}
The first term is Eq.~(\ref{eq:Gcoth}) with ${\hat\kappa}_L=4{\hat T}$.   For $\eta=\eta'$ and ${\hat T}\gg 1$ the remaining terms decay as $e^{-2\sqrt{3}\pi T\tau s}$, where $\tau s$ is the physical distance between the two fluid elements, and are negligible at distances larger than $1/T$.   The contribution of the $L$-modes to the energy correlator at these distances is therefore
\begin{equation}
\label{eq:EEthL}
\langle{\cal E}({\vec n},\zeta){\cal E}({\vec n'},\zeta')\rangle_{c,L}\simeq{{\hat T}\over\pi{\bar w}_0}\coth 2\zeta\coth 2\zeta'\,{\partial^2\over\partial\zeta\partial\zeta'}\coth s.
\end{equation}
Thermal phonons thus generate correlations between detectors at distances much larger than $1/T$.   At equal rapidity and $s\ll 1$ they fall off as $s^{-3}$.   This is the full result for a superfluid, which has no vortex modes.

We now add the $T$-modes.   Their Hamiltonian is purely kinetic,
\begin{equation}
\label{eq:HTconf}
H_T={1\over 2{\bar w}_0}\int d^3{\vec X}\sqrt{h}\,P_T^2,
\end{equation}
where $P_T={\bar w}_0\,\partial_\eta\Pi_T$ is the canonical momentum at this order.   In the thermal state $e^{-H_T/{\hat T}}$ the momentum $P_T$ has a Gaussian distribution, while all values of the displacement $\Pi_T$ are equally likely, because the energy does not depend on it.   This state is not normalizable, and its entropy is divergent~\cite{Goldberger:2025mgb}.  We therefore place the $T$-modes in a pure Gaussian state of the form of Eq.~(\ref{eq:psi}), as in the rest of this paper, and choose its kernel such that $P_T$ has the same distribution as in the thermal state.   Since both distributions are Gaussian, it is enough to match the two-point functions.   In the thermal state the distribution $e^{-H_T/{\hat T}}$ gives
\begin{equation}
\label{eq:PTth}
\langle P^M_T(X)\,P^N_T(X')\rangle={{\bar w}_0{\hat T}\over 2}\,\delta_T^{MN}(X,X'),
\end{equation}
while for a constant kernel Eqs.~(\ref{eq:confPP}) and~(\ref{eq:confS}) give the same expression with ${\hat T}$ replaced by ${\hat\kappa}_T/2$.   The two agree for ${\hat\kappa}_T=2{\hat T}$.   The two states differ in the distribution of $\Pi_T$, which has a finite width in the Gaussian state.   At the order to which we work, the detectors depend on the $T$-modes only through $P_T$, which is conserved.   Their correlators are therefore the same as if the $T$-modes were thermal. From Eq.~(\ref{eq:EElocal}), their contribution to the energy correlator then cancels the first term of Eq.~(\ref{eq:Gth}).   The remaining terms give
\begin{equation}
\label{eq:EEth}
\langle{\cal E}({\vec n},\zeta){\cal E}({\vec n'},\zeta')\rangle_c={8{\hat T}\over\pi{\bar w}_0}\,{\cal L}^{\cal O}_\zeta{\cal L}^{\cal O}_{\zeta'}\left[{1\over\sinh s}\sum_{n=1}^\infty e^{-\mu_n s}\cosh(2\pi n{\hat T}(\eta-\eta'))\right].
\end{equation}
When both $L$ and $T$-modes are included, only the exponentially decaying terms are left, and the connected correlator is negligible at distances larger than $1/T$.   Shorter distances are outside of the regime of validity of hydrodynamics.   The same cancellation takes place in the angular momentum correlator.   The vortex modes are therefore essential for the absence of correlations between separated detectors, which is what one expects of a fluid in equilibrium.   The correlators found in sec.~\ref{sec:example} measure the deviation of the initial state from it.

Energy correlators in a fluid are also of interest in the context of heavy ion collisions.   Ref.~\cite{Barata:2026pgh} gave a unified picture of the angular structure of the energy correlator for the matter produced in these collisions. It identified a range of angles in which the correlator is controlled by the collective hydrodynamic modes, and it pointed out the similarity with the energy correlator in states of large charge~\cite{Cuomo:2025pjp}, which we consider in sec.~\ref{sec:largeQ}. The contribution of the hydrodynamic modes was obtained there from the thermal fluctuations of a fluid at rest. The effective theory used in this paper provides a systematic framework for this regime. It includes the expansion of the fluid, it applies to initial states that are far from equilibrium, and it gives the correlators as a function of the rapidities of the two detectors.

\subsection{Conformal collider observables at large charge}
\label{sec:largeQ}

The detector correlators of the conformal fluid are closely related to observables that have been studied in conformal collider physics. In ref.~\cite{Cuomo:2025pjp}, energy correlators were computed in states created by a scalar primary operator of large $U(1)$ charge $Q$. Through the state-operator map, such a state is a superfluid on the cylinder $\mathbb{R}\times S^3$, whose phonons propagate with $c_s^2=1/3$, exactly as the $L$-modes of the conformal fluid do on $\mathbb{R}\times\Hthree$. In this section we make the relation precise.   
We first describe the calculation of ref.~\cite{Cuomo:2025pjp} on $S^3$, emphasizing how the quantum state is prepared and how the detectors are defined.   The parts of this discussion that concern the superfluid are a review, which we include to make the paper self-contained and to compare with the Milne fluid.
We then show that the same energy correlator can be obtained from the $L$-sector of the Milne fluid by analytic continuation from $\Hthree$ to $S^3$, supplemented by a sum over images that accounts for the compactness of the sphere. Apart from providing a check of our formalism, this route yields a simple position space representation of the phonon propagator, which makes it straightforward to go beyond leading order in the collinear limit. The comparison also makes clear what is specific to the perfect fluid, namely the freedom to choose the initial state $|\psi_0\rangle$ and the presence of $T$-modes, neither of which has a counterpart in the large charge calculation.

We begin with a review of the large charge state in the grand canonical ensemble formulation of the superfluid employed in~\cite{Cuomo:2025pjp}.   At leading order in derivatives, the superfluid is described by a scalar $\chi(x)$ with a shift symmetry and the Weyl invariant action
\begin{equation}
\label{eq:sfaction}
S={c\over 4}\int d^4x\sqrt{-g}\,{\cal X}^2,\qquad {\cal X}=-g^{\mu\nu}\partial_\mu\chi\partial_\nu\chi,
\end{equation}
where $c$ is a dimensionless constant.   We take the metric on the cylinder to be $ds^2=-d{\hat t}^2+d\sigma^2+\sin^2\!\sigma\,d\Omega^2_{S^2}$, and the background to be ${\bar\chi}=\mu{\hat t}$.   The charge is that of the Noether current $J^\mu= -c{\cal X}\partial^\mu\chi$, while the energy on the unit sphere equals the scaling dimension $\Delta_Q$ of the operator.  Integrating over the volume $2\pi^2$ of $S^3$ gives
\begin{equation}
\label{eq:QDelta}
Q=2\pi^2c\mu^3,\qquad \Delta_Q=2\pi^2{\bar\rho}={3\pi^2\over 2}c\mu^4,
\end{equation}
and the enthalpy density is ${\bar\rho}+{\bar p}=c\mu^4$.   Writing $\chi=\mu{\hat t}+\xi$, the action for the phonon field $\xi$ is
\begin{equation}
\label{eq:Sxi}
S_2={3c\mu^2\over 2}\int d{\hat t}\int_{S^3} d\Omega \left[(\partial_{\hat t}\xi)^2-{1\over 3}(\nabla\xi)^2\right],
\end{equation}
so that the modes with angular momentum $\ell$ on $S^3$ have frequency $\omega_\ell=\sqrt{\ell(\ell+2)/3}$.

The state is prepared by a Euclidean path integral.   In terms of the Euclidean cylinder time ${\hat t}_E$, inserting the operator at the origin of flat space amounts to specifying the state at ${\hat t}_E\rightarrow-\infty$.   Evolution up to ${\hat t}_E=0$ then suppresses each phonon excitation by a factor $e^{-\omega_\ell|{\hat t}_E|}$, so that only the ground state $|Q\rangle$ at fixed charge survives.   To quadratic order, its wavefunctional is
\begin{equation}
\label{eq:Euclid}
\langle\xi|Q\rangle=\int^{\xi({\hat t}_E=0)=\xi}_{{\hat t}_E = -\infty}D\xi\, e^{-S_E[\xi]}\propto\exp\left[-{3c\mu^2\over 2}\sum_{\ell\geq 1,j,m}\omega_\ell\,|\xi_{\ell jm}|^2\right].
\end{equation}
It serves as the initial condition for the Lorentzian evolution on $\mathbb{R}\times S^3$, with the conjugate state obtained in the same way from ${\hat t}_E\rightarrow+\infty$.   

In the Milne fluid, by contrast, there is no Euclidean evolution.   The state $|\psi_0\rangle$ is specified directly on the hypersurface $\tau=\tau_0$ by the Gaussian in Eq.~(\ref{eq:psi}), whose kernels $\kappa_{L,T}(\nu)$ are inputs.   
The two constructions agree in the $L$-sector if we choose ${\hat\kappa}_L(\nu)=\epsilon_\nu$.   This is the kernel that would result from Euclidean evolution on $\mathbb{R}\times\Hthree$, and is the analog of $\omega_\ell$ in Eq.~(\ref{eq:Euclid}).     
The $T$-modes, on the other hand, have no analog of this construction.   Since they have zero frequency, they are not suppressed by Euclidean evolution:   each mode behaves as a free particle, whose wavefunction spreads indefinitely instead of relaxing to a normalizable ground state.   The kernel $\kappa_T(\nu)$ is therefore not determined by a Euclidean path integral, and has to be specified as part of the initial state at finite time, as we have done here.   To compare with the superfluid, which is irrotational, we choose the state in which the vortices are absent, by taking ${\hat\kappa}_T\rightarrow 0$.   In this limit the $T$-mode contribution to the energy detectors, which is proportional to ${\hat\kappa}_T$, vanishes.

The definition of the detectors is also different.   The cylinder is mapped to Minkowski space by $x^0\pm r=\tan{1\over 2}({\hat t}\pm\sigma)$, with $r=|{\vec x}|$, under which the superfluid becomes an expanding drop of finite energy $\Delta_Q$.   Rather than following the worldline of a static observer, the detectors are now placed at future null infinity, where they measure the energy per unit solid angle integrated over the retarded time $u=x^0-r$,
\begin{equation}
\label{eq:Enull}
{\cal E}_+({\vec n})=\lim_{r\rightarrow\infty}r^2\int_{-\infty}^\infty du\,n_iT^{0i}(u+r,r{\vec n}).
\end{equation}
On the cylinder, this limit corresponds to the null line ${\hat t}=\pi-\sigma$, $0<\sigma<\pi$, with $u=\cot\sigma$.   Only the null component of the energy-momentum tensor contributes, $r^2n_iT^{0i}\rightarrow 4\sin^6\!\sigma\,T_{VV}$ with $V={\hat t}-\sigma$, and to linear order in $\xi$ we find
\begin{equation}
\label{eq:Exi}
{\cal E}_+({\vec n})=c\mu^4\int_0^\pi d\sigma\sin^4\!\sigma\left[1+{4\over\mu}{\cal L}_\sigma\xi\right]_{{\hat t}=\pi-\sigma},\qquad {\cal L}_\sigma=\partial_{\hat t}-{1\over 2}\partial_\sigma.
\end{equation}
The first term gives $\langle{\cal E}_+\rangle=\Delta_Q/4\pi$. Because $S^3$ is compact, the total energy is finite, and future null infinity is mapped to the null line ${\hat t}=\pi-\sigma$ at finite values of the cylinder coordinates, where the fluid is regular.   The limit $r\rightarrow\infty$ therefore exists without the need for a quench. 

For two detectors separated by an angle $\theta$, the correlator is $\langle{\cal E}_+{\cal E}_+\rangle/\langle{\cal E}_+\rangle^2=1+C_Q(\theta)/\Delta_Q+\cdots$, with
\begin{equation}
\label{eq:EEC}
C_Q(\theta)={512\over 9}\int_0^\pi d\sigma_1 d\sigma_2\,\sin^4\!\sigma_1\sin^4\!\sigma_2\left[{\cal L}_{\sigma_1}{\cal L}_{\sigma_2}G_{S^3}({\hat t}_{12},\sigma_{12})\right]_{{\hat t}_i=\pi-\sigma_i}.
\end{equation}
Here $\cos\sigma_{12}=\cos\sigma_1\cos\sigma_2+\sin\sigma_1\sin\sigma_2\cos\theta$ defines the geodesic distance on $S^3$, and $G_{S^3}$ is the Wightman function of the canonically normalized phonon in the state Eq.~(\ref{eq:Euclid}),
\begin{equation}
\label{eq:Gmodes}
G_{S^3}({\hat t},\sigma)=\sum_{\ell\geq 1}{e^{-i\omega_\ell{\hat t}}\over 2\omega_\ell}\,{\ell+1\over 2\pi^2}\,{\sin((\ell+1)\sigma)\over\sin\sigma},
\end{equation}
where the term with $\ell=0$ does not contribute at fixed charge.

We now obtain the same result from the Milne fluid, without a quench.   The analog of $T_{VV}$ is the component of the energy-momentum tensor along the null vector ${\bar P}^M=(1,-{\vec n})$.   For $c_s^2=1/3$, the combination ${\bar w}_0=({\bar\rho}+{\bar p})\tau^4$ is constant, and to linear order in the fluctuations
\begin{equation}
\label{eq:Econf}
{\cal T}(\tau,X)\equiv{\tau^4e^{-2\zeta}\over{\bar w}_0}\,T_{MN}{\bar P}^M{\bar P}^N=1+{4\over 3}\nabla\cdot\Pi-2\,\partial_\eta\pi^\zeta,
\end{equation}
where $\pi^\zeta=(\partial X_M/\partial\zeta)\Pi^M$.   The flux $F_{\cal O}$ measured by the static detectors of the previous section, normalized to its background value, has the same form, with the last term multiplied by $\coth 2\zeta$, and coincides with Eq.~(\ref{eq:Econf}) for $\zeta\rightarrow\infty$.   For an $L$-mode, $\Pi^M_L=\nabla^M\psi$, the equation of motion $\partial_\eta^2\psi={1\over 3}\nabla^2\psi$ implies that ${\cal T}-1=4{\cal L}_\zeta\partial_\eta\psi$, with ${\cal L}_\zeta=\partial_\eta-{1\over 2}\partial_\zeta$.  
This has the same form as Eq.~(\ref{eq:Exi}), with $\partial_\eta\psi$ playing the role of $\xi/\mu$.   To see why, we compare the velocity in the two descriptions.   The superfluid is a perfect fluid with pressure ${c\over 4}{\cal X}^2$ and velocity $u_\mu=-\partial_\mu\chi/\sqrt{\cal X}$.   For $\chi=\mu{\hat t}+\xi$ the velocity fluctuation is $\delta u_I=-\partial_I\xi/\mu$ to linear order.   In the Milne fluid the velocity fluctuation is $\delta u_I=-\partial_\eta\pi_I$, which for the $L$-modes is equal to $-\partial_I\partial_\eta\psi$.   The two agree if
\begin{equation}
\label{eq:xipsi}
\xi=\mu\,\partial_\eta\psi.
\end{equation}
The velocity of the $T$-modes is not a gradient, and they have no counterpart in the superfluid.

For ${\hat\kappa}_L(\nu)=\epsilon_\nu$, the $L$-sector contribution to the connected two-point function is then
\begin{equation}
\label{eq:EEH3}
\langle{\cal T}(\tau,X)\,{\cal T}(\tau',X')\rangle_{c,L}={16\over 3{\bar w}_0}{\cal L}_\zeta{\cal L}_{\zeta'}G_{\Hthree}(\eta-\eta',s),
\end{equation}
where $s$ is the geodesic distance between $X$ and $X'$, $\cosh s=-X\cdot X'$.   The propagator $G_{\Hthree}$ is given by an integral over the bi-harmonic functions $\Omega_\nu(s)=2\nu\sin\nu s/(\pi\sinh s)$ of sec.~\ref{sec:harmonics}, which can be done in closed form by the change of variables $\nu=\sinh y$, followed by a shift in $y$,
\begin{equation}
\label{eq:GH3}
G_{\Hthree}(\eta,s)={1\over 2}\int_0^\infty{d\nu\over 2\pi}\,{e^{-i\epsilon_\nu\eta}\over 2\epsilon_\nu}\,\Omega_\nu(s)={\sqrt{3}\over 4\pi^2}{s\over\sinh s}{K_1(\varrho)\over\varrho},\qquad\varrho^2=s^2-{1\over 3}\eta^2,
\end{equation}
where $K_1$ is a modified Bessel function.

The two calculations are related by the analytic continuation
\begin{equation}
\label{eq:cont}
\eta\rightarrow i{\hat t},\qquad\zeta\rightarrow i\sigma,\qquad s\rightarrow i\sigma_{12},\qquad{\bar w}_0\rightarrow c\mu^4,
\end{equation}
which turns the metric on $\mathbb{R}\times\Hthree$ into minus that on $\mathbb{R}\times S^3$. The continuation is a change of variables, ${\cal L}_\zeta\rightarrow-i{\cal L}_\sigma$, and it does not matter whether the detector derivatives are taken before or after it.   Eq.~(\ref{eq:EEH3}) is then mapped to the integrand of Eq.~(\ref{eq:EEC}), up to the choice of propagator.   The continuation of $G_{\Hthree}$ by itself is not equal to $G_{S^3}$:   the factor $s/\sinh s$ in Eq.~(\ref{eq:GH3}) becomes $\sigma_{12}/\sin\sigma_{12}$, which diverges when the two points are antipodal, $\sigma_{12}=\pi$, while $G_{S^3}$ is regular there.   The reason is that the geodesic between two points on $\Hthree$ is unique, while on $S^3$ sound can also propagate around the sphere.   Because $\cosh s$ is invariant under $s\rightarrow s+2\pi in$, each of the functions obtained by $s\rightarrow i(\sigma_{12}+2\pi n)$ solves the same wave equation, and the solution that is regular at the antipodal point is the sum over images
\begin{equation}
\label{eq:images}
G_{S^3}({\hat t},\sigma)=-{\sqrt{3}\over 8\pi}\sum_{n=-\infty}^\infty{\sigma+2\pi n\over\sin\sigma}{Y_1(\varrho_n)\over\varrho_n},\qquad\varrho_n^2=(\sigma+2\pi n)^2-{1\over 3}{\hat t}^{\,2},
\end{equation}
where $Y_1$ is the Bessel function of the second kind, and the sum is performed after acting with the detector derivatives ${\cal L}_{\sigma_1}{\cal L}_{\sigma_2}$.   The continuation of $K_1$ also generates terms proportional to $iJ_1(\varrho_n)$, but these cancel in the sum over images, as required by the fact that points on the two null lines lie outside of each other's sound cone, where the correlator is real.   We have verified numerically that Eqs.~(\ref{eq:Gmodes}) and~(\ref{eq:images}) lead to the same $C_Q(\theta)$.

The representation in Eq.~(\ref{eq:images}) is particularly useful in the collinear limit $\theta\rightarrow 0$, which is dominated by the region $|\sigma_1-\sigma_2|\sim\theta\sin\sigma_1$ where the points on the two null lines approach each other.   There only the $n=0$ term, i.e. the direct continuation of the $\Hthree$ propagator, is singular, and expanding it at short distances yields
\begin{equation}
\label{eq:collinear}
C_Q(\theta)={\sqrt{2}\over\pi}\left[-{128\over 45}\theta^{-3}+{1784\over 315}\,\theta^{-1}+{316969\over 18900}\,\theta+\cdots\right]+\mbox{(even powers of $\theta$)}.
\end{equation}
The leading term agrees with ref.~\cite{Cuomo:2025pjp}.   The odd powers of $\theta$ are determined entirely by the $n=0$ term, while the even ones receive contributions from the whole range of $\sigma_{1,2}$ and from all of the images.

Two comments are in order.   First, Eq.~(\ref{eq:cont}) relates correlators in two different states.   The Milne flow fills the entire forward lightcone and has infinite energy, while the large charge state is a drop of finite energy.   Moreover, the superfluid is irrotational, so only the $L$-sector of the fluid is captured by the continuation.   Second, we have presented results for the ground state $|Q\rangle$ in Eq.~(\ref{eq:Euclid}), whereas ref.~\cite{Cuomo:2025pjp} considers an eigenstate of the total momentum.   At this order, the two differ only by a disconnected contribution to $C_Q(\theta)$, which is a smooth function of $\theta$ fixed by the one-point function of ${\cal E}_+({\vec n})$, and can be added separately.   It does not involve the phonon propagator, and does not affect the odd powers of $\theta$ in Eq.~(\ref{eq:collinear}).

\section{Conclusions}

In this paper we studied the asymptotic observables of a quantum fluid that expands radially and fills the forward lightcone of a point in Minkowski spacetime.   We quantized the hydrodynamic fluctuations about the Milne flow in $O(3,1)$ invariant Gaussian states, which are specified by two functions $\kappa_L(\nu)$ and $\kappa_T(\nu)$ of the spectral parameter on $\Hthree$.   The observables are the correlators of the fluxes of energy and angular momentum recorded by static detectors at a distance $R\rightarrow\infty$ from the center of the expansion.   These detectors follow timelike worldlines.   Once they enter the lightcone they sit at the conformal boundary of the hyperbolic slices, and they are labeled by a direction ${\vec n}$ and by the rapidity $\zeta$ of the fluid element that they see.

For $c_s^2\neq 1/3$ the detector correlators have a finite limit as $R\rightarrow\infty$ only if the fluid makes a transition to a phase of free-streaming particles.   When the transition is fast, it is described by an effective theory localized on the spacelike surface of constant density where it takes place, and at leading order by a jump condition for the hydrodynamic modes.   One finds that in the Gaussian approximation, the energy correlator then measures the effects of phonons alone.   It has acoustic oscillations for detectors inside the sound horizon, and a tail outside of it that depends on the initial state and on the evolution during the hydrodynamic phase.   On the other hand, the angular momentum correlator is sensitive to the vortex modes, whose contribution is fixed by the initial state, as a consequence of vorticity conservation.

For the conformal fluid, $c_s^2=1/3$, the fluctuations evolve as they would on the static spacetime $\mathbb{R}\times\Hthree$, and no quench is needed.   In a state without spatial correlations the energy correlator is given in closed form in Eq.~(\ref{eq:EElocal}), and the phonons and the vortex modes contribute to it with opposite signs.   In a thermal state the two contributions cancel, up to terms that are exponentially small at distances larger than the inverse temperature.   The correlations between separated detectors therefore measure the deviation of the initial state from equilibrium.   The comparison with states of large charge involves a different detector.   Such a state has finite energy, and its detectors sit at future null infinity, where they measure the null component of the energy-momentum tensor integrated over retarded time, Eq.~(\ref{eq:Enull}).   We therefore considered the same null component in the Milne fluid, Eq.~(\ref{eq:Econf}), which agrees with the flux seen by a static detector at large rapidity.   When the vortex modes are removed and the phonons are in their ground state, its two-point function continues from $\Hthree$ to $S^3$, up to a sum over images.   Integrated over the null lines of the two detectors, it reproduces the energy correlator of ref.~\cite{Cuomo:2025pjp}, and gives its expansion in the collinear limit, Eq.~(\ref{eq:collinear}).  

Our results were obtained at quadratic order in the fluctuations and in Gaussian states, where only the two-point functions of the detectors are non-trivial.   At this order the quantum fluid is hard to distinguish from a classical fluid with random initial conditions.   True quantum effects appear at the next order in $1/{\hat w}$, where ${\hat w}$ is the parameter defined in Eq.~(\ref{eq:what}).   These are the one-loop corrections to the two-point functions, which involve both phonons and vortex modes as in ref.~\cite{Goldberger:2025mgb}, and the tree-level three-point functions such as $\langle{\cal E}{\cal E}{\cal E}\rangle$.   The three-point functions would also show whether the two-dimensional structure found in sec.~\ref{sec:2D} is more than a property of harmonic analysis on $\Hthree$.

The Milne flow is a toy model.   It has infinite total energy, and more symmetry than the flows that are relevant to heavy ion collisions.   A more realistic background is Gubser flow~\cite{Gubser:2010ze,Gubser:2010ui}, a solution of conformal hydrodynamics with finite transverse size that expands both radially and along the beam axis.   A Weyl transformation maps it to a fluid at rest on $dS_3\times\mathbb{R}$~\cite{Gubser:2010ui}, in the same way that the Milne flow is mapped to a fluid at rest on $\mathbb{R}\times\Hthree$.   The methods of sec.~\ref{sec:conformal} should then apply, with the harmonics on $\Hthree$ replaced by those on the spatial slices $S^2\times\mathbb{R}$ of this spacetime.   The difference is that $dS_3\times\mathbb{R}$ expands in time, so that the mode equations have time dependent coefficients and their solutions are more complicated than those of sec.~\ref{sec:conformal}. 

Another possible direction is the non-relativistic limit, which may be relevant to experiments with ultracold atoms.   In such experiments a gas is released from a trap, and the correlations in its density are measured after a period of expansion~\cite{PhysRevA.70.013603,Folling:2005}.   Acoustic oscillations have also been observed in an atomic superfluid after a quench~\cite{doi:10.1126/science.1237557}.   These setups are reminiscent of the detectors and of the quench considered here, and it would be interesting to see whether our formalism can be adapted to them.

 Finally, we saw in sec.~\ref{sec:2D} that, when both detectors are at large rapidity, the correlators for a class of initial states take the form of two-point functions of a two-dimensional theory on the celestial sphere. This form holds for both the boundary correlators at $c_s^2\neq 1/3$ in sec.~\ref{sec:detectors} as well as the conformal case $c_s^2=1/3$ in sec.~\ref{sec:conformal}.  It would be interesting to include dynamical gravity into the analysis of the boundary limit.   The background spacetime is then an open Friedmann-Robertson-Walker universe, but if the background flow is dilute, $G_N{\bar\rho}\,\tau^2\ll 1$, spacetime curvature is a  small perturbation of the Milne solution that decays at late times.  Incorporating the effects of dynamical gravity would allow us to test if the two-dimensional field theory structure on the conformal boundary of Milne hydrodynamics also contains an energy-momentum tensor and its associated Ward identities, as was found to be the case~\cite{Kapec:2016jld} in asymptotically flat spacetimes, also~\cite{Cheung:2016iub} in the context of the same hyperbolic slicing of flat spacetime that characterizes the hydrodynamic flow we studied in this paper.

 \section*{Acknowledgments}
 We thank Robin Karlsson, Matvey Kuzmin and  Andrey Sadofyev for discussions.  The authors acknowledge helpful discussions with Google Gemini and Anthropic's Claude Fable 5.1-5.2 throughout the course of this project.  Anthropic's Opus 5.5-5.6 and Fable 5.2, and OpenAI's ChatGPT Astra 6.3 assisted with proofreading and verification of mathematical results.  Fable 5.2 was used to generate figures and assist with the preparation of the bibliography.    In addition, W.G. acknowledges support from Anthropic through its Claude Team plan for scientists, and OpenAI for sponsored access through its ChatGPT for Academic Researchers program, as well as support for AI research tools from the Yale Department of Physics and the Office of the FAS Dean of Science.  The work of P.T. has been supported by UK Research and Innovation (UKRI) grant no. UKRI8043 in partnership with the US National Science Foundation (NSF). The authors take full responsibility for any misconceptions or mistakes appearing in this manuscript.

\bibliography{quantum_hydro_refs}
\bibliographystyle{JHEP}
\end{document}